\documentclass[10pt,twocolumn,letterpaper]{article}

\makeatletter
\RequirePackage{times}    
\RequirePackage{xspace}
\RequirePackage[dvipsnames]{xcolor}
\RequirePackage{graphicx}
\RequirePackage{amsmath}
\RequirePackage{amssymb}
\RequirePackage{booktabs}
\RequirePackage[numbers,sort&compress]{natbib}
\RequirePackage{silence}  
\RequirePackage{etoolbox}

\RequirePackage[format=plain,labelformat=simple,labelsep=period,font=small,compatibility=false]{caption}
\RequirePackage[font=footnotesize,skip=3pt,subrefformat=parens]{subcaption}

\newtoggle{cvprfinal}        
\newtoggle{cvprrebuttal}     
\newtoggle{cvprpagenumbers}  
\toggletrue{cvprfinal}
\togglefalse{cvprrebuttal}
\toggletrue{cvprpagenumbers}

\iftoggle{cvprrebuttal}{%
  \ActivateWarningFilters[rebuttal]
}{}

\RequirePackage[hyphens]{url}
\newcommand{\@EveryShipout@Hook}{}
\newcommand{\@EveryShipout@AtNextHook}{}
\newcommand*{\EveryShipout}[1]
   {\g@addto@macro\@EveryShipout@Hook{#1}}
\newcommand*{\AtNextShipout}[1]
   {\g@addto@macro\@EveryShipout@AtNextHook{#1}}
\newcommand{\@EveryShipout@Shipout}{%
   \afterassignment\@EveryShipout@Test
   \global\setbox\@cclv= %
   }
\newcommand{\@EveryShipout@Test}{%
   \ifvoid\@cclv\relax
      \aftergroup\@EveryShipout@Output
   \else
      \@EveryShipout@Output
   \fi%
   }
\newcommand{\@EveryShipout@Output}{%
   \@EveryShipout@Hook%
   \@EveryShipout@AtNextHook%
      \gdef\@EveryShipout@AtNextHook{}%
   \@EveryShipout@Org@Shipout\box\@cclv%
   }
\newcommand{\@EveryShipout@Org@Shipout}{}
\newcommand*{\@EveryShipout@Init}{%
   \message{ABD: EveryShipout initializing macros}%
   \let\@EveryShipout@Org@Shipout\shipout
   \let\shipout\@EveryShipout@Shipout
   }
\AtBeginDocument{\@EveryShipout@Init}

\newcommand\LenToUnit[1]{#1\@gobble}
\newcommand\AtPageUpperLeft[1]{%
  \begingroup
    \@tempdima=0pt\relax\@tempdimb=\ESO@yoffsetI\relax
    \put(\LenToUnit{\@tempdima},\LenToUnit{\@tempdimb}){#1}%
  \endgroup
}

\newcommand\AtTextUpperLeft[1]{%
  \begingroup
    \setlength\@tempdima{1in}%
    \ifodd\c@page%
      \advance\@tempdima\oddsidemargin%
    \else%
      \advance\@tempdima\evensidemargin%
    \fi%
    \@tempdimb=\ESO@yoffsetI\relax\advance\@tempdimb-1in\relax%
    \advance\@tempdimb-\topmargin%
    \advance\@tempdimb-\headheight\advance\@tempdimb-\headsep%
    \put(\LenToUnit{\@tempdima},\LenToUnit{\@tempdimb}){#1}%
  \endgroup
}

\newcommand{\ESO@HookI}{} \newcommand{\ESO@HookII}{}
\newcommand{\ESO@HookIII}{}
\newcommand{\AddToShipoutPicture}{%
  \@ifstar{\g@addto@macro\ESO@HookII}{\g@addto@macro\ESO@HookI}}
\newcommand{\ClearShipoutPicture}{\global\let\ESO@HookI\@empty}
\newcommand\ESO@isMEMOIR[1]{}
\@ifclassloaded{memoir}{\renewcommand\ESO@isMEMOIR[1]{#1}}{}
\newcommand{\@ShipoutPicture}{%
  \bgroup
    \@tempswafalse%
    \ifx\ESO@HookI\@empty\else\@tempswatrue\fi%
    \ifx\ESO@HookII\@empty\else\@tempswatrue\fi%
    \ifx\ESO@HookIII\@empty\else\@tempswatrue\fi%
    \if@tempswa%
      \@tempdima=1in\@tempdimb=-\@tempdima%
      \advance\@tempdimb\ESO@yoffsetI%
      \ESO@isMEMOIR{%
        \advance\@tempdima\trimedge%
        \advance\@tempdima\paperwidth%
        \advance\@tempdima-\stockwidth%
        \if@twoside\ifodd\c@page\else%
          \advance\@tempdima-2\trimedge%
          \advance\@tempdima-\paperwidth%
          \advance\@tempdima\stockwidth%
        \fi\fi%
        \advance\@tempdimb\trimtop}%
      \unitlength=1pt%
      \global\setbox\@cclv\vbox{%
        \vbox{\let\protect\relax
          \pictur@(0,0)(\strip@pt\@tempdima,\strip@pt\@tempdimb)%
            \ESO@HookIII\ESO@HookI\ESO@HookII%
            \global\let\ESO@HookII\@empty%
          \endpicture}%
          \nointerlineskip%
        \box\@cclv}%
    \fi
  \egroup
}
\EveryShipout{\@ShipoutPicture}
\RequirePackage{keyval}
\newif\ifESO@dvips\ESO@dvipsfalse
\newif\ifESO@texcoord\ESO@texcoordfalse

\AtBeginDocument{%
  \IfFileExists{color.sty}
  {%
    \RequirePackage{color}
    \let\ESO@color=\color\let\ESO@colorbox=\colorbox
    \let\ESO@fcolorbox=\fcolorbox
  }{}
  \@ifundefined{Gin@driver}{}%
  {%
    \ifx\Gin@driver\@empty\else%
      \filename@parse{\Gin@driver}\def\reserved@a{dvips}%
      \ifx\filename@base\reserved@a\ESO@dvipstrue\fi%
    \fi
  }%
  \ifx\pdfoutput\undefined\else
    \ifx\pdfoutput\relax\else
      \ifcase\pdfoutput\else
        \ESO@dvipsfalse%
      \fi
    \fi
  \fi
}
\ifESO@texcoord
  \def\ESO@yoffsetI{0pt}\def\ESO@yoffsetII{-\paperheight}
\else
  \def\ESO@yoffsetI{\paperheight}\def\ESO@yoffsetII{0pt}
\fi

\font\cvprtenhv  = phvb at 8pt 
\font\elvbf  = ptmb scaled 1100
\font\tenbf  = ptmb scaled 1000

\iftoggle{cvprpagenumbers}{}{%
  \pagestyle{empty}
}

\AtBeginDocument{%
  \@ifclassloaded{article}{}{%
    \PackageError{cvpr}{Package only meant to be used with document class `article'}{Change document class to `article'.}
  }
  \@ifclasswith{article}{10pt}{}{%
    \PackageWarningNoLine{cvpr}{Incorrect font size specified - CVPR requires 10-point fonts. Please load document class `article' with `10pt' option}
  }
  \@ifclasswith{article}{twocolumn}{}{%
    \PackageWarningNoLine{cvpr}{Single column document - CVPR requires papers to have two-column layout. Please load document class `article' with `twocolumn' option}
  }
  \@ifclasswith{article}{letterpaper}{}{%
    \PackageWarningNoLine{cvpr}{Incorrect paper size - CVPR uses paper size `letter'. Please load document class `article' with `letterpaper' option}
  }
  \iftoggle{cvprfinal}{%
    \@ifpackageloaded{hyperref}{}{%
      \PackageWarningNoLine{cvpr}{Package `hyperref' is not loaded, but highly recommended for camera-ready version}
    }
  }{%
    \@ifpackageloaded{hyperref}{
      \@ifpackagewith{hyperref}{pagebackref}{}{
        \PackageWarningNoLine{cvpr}{Package `hyperref' is not loaded with option `pagebackref', which is strongly recommended for review version}
      }
    }{%
      \PackageWarningNoLine{cvpr}{Package `hyperref' is not loaded, but strongly recommended for review version}
    }
  }
}

\def\@maketitle{
   \newpage
   \null
   \iftoggle{cvprrebuttal}{\vspace*{-.3in}}{\vskip .375in}
   \begin{center}
      \iftoggle{cvprrebuttal}{{\large \bf \@title \par}}{{\Large \bf \@title \par}}
      \iftoggle{cvprrebuttal}{\vspace*{-22pt}}{\vspace*{24pt}}{
        \large
        \lineskip .5em
        \begin{tabular}[t]{c}
          \iftoggle{cvprfinal}{
            \@author
          }{
            \iftoggle{cvprrebuttal}{}{
              Anonymous \confName~submission
            }
          }
        \end{tabular}
        \par
      }
      \vskip .5em
      \vspace*{12pt}
   \end{center}
}

\def\abstract{%
   \iftoggle{cvprpagenumbers}{}{%
     \thispagestyle{empty}
   }
   \centerline{\large\bf Abstract}%
   \vspace*{12pt}\noindent%
   \it\ignorespaces%
}

\def\affiliation#1{\gdef\@affiliation{#1}} \gdef\@affiliation{}

\def\cvprsection{\@startsection {section}{1}{\z@}
   {-10pt plus -2pt minus -2pt}{7pt} {\large\bf}}
\def\cvprssect#1{\cvprsection*{#1}}
\def\cvprsect#1{\cvprsection{\texorpdfstring{\hskip -1em.~}{}#1}}
\def\section{\@ifstar\cvprssect\cvprsect}

\def\cvprsubsection{\@startsection {subsection}{2}{\z@}
   {-8pt plus -2pt minus -2pt}{5pt} {\elvbf}}
\def\cvprssubsect#1{\cvprsubsection*{#1}}
\def\cvprsubsect#1{\cvprsubsection{\texorpdfstring{\hskip -1em.~}{}#1}}
\def\subsection{\@ifstar\cvprssubsect\cvprsubsect}

\def\cvprsubsubsection{\@startsection {subsubsection}{3}{\z@}
   {-6pt plus -2pt minus -2pt}{3pt} {\tenbf}}
\def\cvprssubsubsect#1{\cvprsubsubsection*{#1}}
\def\cvprsubsubsect#1{\cvprsubsubsection{\texorpdfstring{\hskip -1em.~}{}#1}}
\def\subsubsection{\@ifstar\cvprssubsubsect\cvprsubsubsect}

\iftoggle{cvprfinal}{
  \makeatletter
  \providecommand{\@LN}[2]{}
  \makeatother
}{
  \makeatletter
  \newbox\cvprrulerbox
  \newcount\cvprrulercount
  \newdimen\cvprruleroffset
  \newdimen\cv@lineheight
  \newdimen\cv@boxheight
  \newbox\cv@tmpbox
  \newcount\cv@refno
  \newcount\cv@tot
  \newcount\cv@tmpc@ \newcount\cv@tmpc
  \def\fillzeros[#1]#2{\cv@tmpc@=#2\relax\ifnum\cv@tmpc@<0\cv@tmpc@=-\cv@tmpc@\fi
  \cv@tmpc=1 %
  \loop\ifnum\cv@tmpc@<10 \else \divide\cv@tmpc@ by 10 \advance\cv@tmpc by 1 \fi
    \ifnum\cv@tmpc@=10\relax\cv@tmpc@=11\relax\fi \ifnum\cv@tmpc@>10 \repeat
  \ifnum#2<0\advance\cv@tmpc1\relax-\fi
  \loop\ifnum\cv@tmpc<#1\relax0\advance\cv@tmpc1\relax\fi \ifnum\cv@tmpc<#1 \repeat
  \cv@tmpc@=#2\relax\ifnum\cv@tmpc@<0\cv@tmpc@=-\cv@tmpc@\fi \relax\the\cv@tmpc@}%
  \makeatother

  \RequirePackage[switch,mathlines]{lineno}

  \setlength{\linenumbersep}{.75cm}

  \RequirePackage{etoolbox} 

  \newcommand*\linenomathpatch[1]{%
    \expandafter\pretocmd\csname #1\endcsname {\linenomath}{}{}%
    \expandafter\pretocmd\csname #1*\endcsname {\linenomath}{}{}%
    \expandafter\apptocmd\csname end#1\endcsname {\endlinenomath}{}{}%
    \expandafter\apptocmd\csname end#1*\endcsname {\endlinenomath}{}{}%
  }
  \newcommand*\linenomathpatchAMS[1]{%
    \expandafter\pretocmd\csname #1\endcsname {\linenomathAMS}{}{}%
    \expandafter\pretocmd\csname #1*\endcsname {\linenomathAMS}{}{}%
    \expandafter\apptocmd\csname end#1\endcsname {\endlinenomath}{}{}%
    \expandafter\apptocmd\csname end#1*\endcsname {\endlinenomath}{}{}%
  }

  \expandafter\ifx\linenomath\linenomathWithnumbers
  \let\linenomathAMS\linenomathWithnumbers
  \patchcmd\linenomathAMS{\advance\postdisplaypenalty\linenopenalty}{}{}{}
  \else
  \let\linenomathAMS\linenomathNonumbers
  \fi

  \linenumbers
  \AtBeginDocument{%
    \linenomathpatch{equation}%
    \linenomathpatchAMS{gather}%
    \linenomathpatchAMS{multline}%
    \linenomathpatchAMS{align}%
    \linenomathpatchAMS{alignat}%
    \linenomathpatchAMS{flalign}%
  }

  \AddToShipoutPicture{%
    \color[rgb]{.5,.5,1}

        \def\pid{\parbox{1in}{\begin{center}\bf\sf{\small \confName}\end{center}}}
    \AtTextUpperLeft{
      \put(\LenToUnit{-65pt},\LenToUnit{45pt}){\pid}
      \put(\LenToUnit{\textwidth-12pt},\LenToUnit{45pt}){\pid}
    }
    \AtTextUpperLeft{
      \put(0,\LenToUnit{1cm}){\parbox{\textwidth}{\centering\cvprtenhv
      \confName~\confYear~Submission. CONFIDENTIAL REVIEW COPY.  DO NOT DISTRIBUTE.}}
    }
  }
} 

\makeatletter
\DeclareRobustCommand\onedot{\futurelet\@let@token\@onedot}
\def\@onedot{\ifx\@let@token.\else.\null\fi\xspace}

\makeatother

\let\titleold\title
\renewcommand{\title}[1]{\titleold{#1}\newcommand{\thetitle}{#1}}
\def\maketitlesupplementary
   {
   \newpage
       \twocolumn[
        \centering
        \Large
        \textbf{\thetitle}\\
        \vspace{0.5em}Supplementary Material \\
        \vspace{1.0em}
       ] 
   }

\AtEndPreamble{
    \usepackage[capitalize]{cleveref}
    \crefname{section}{Sec.}{Secs.}
    \Crefname{section}{Section}{Sections}
    \Crefname{table}{Table}{Tables}
    \crefname{table}{Tab.}{Tabs.}
}

\RequirePackage[shortlabels,inline]{enumitem}
\setlist[itemize]{noitemsep,leftmargin=*,topsep=0em}
\setlist[enumerate]{noitemsep,leftmargin=*,topsep=0em}
\makeatother 

\usepackage{hyphenat}
\definecolor{cvprblue}{rgb}{0.21,0.49,0.74}
\usepackage[pagebackref,breaklinks,colorlinks,allcolors=cvprblue]{hyperref}
 
\def\confName{CVPR}
\def\confYear{2027}

\title{CLOUPE: Contrast- and Acceleration-Conditioned Sampling and Reconstruction for Accelerated MRI}

\author{
  Ilias I. Giannakopoulos$^1$, \quad Marcelo V. Zibetti$^{1,2}$, \quad Patricia M. Johnson$^{1,2}$, \\
  \quad Steven H. Baete$^1$, \quad Sumit Chopra$^{1,2,3}$, \quad Li Feng$^{1,2}$, \quad Riccardo Lattanzi$^{1,2}$ \\[2mm]
  $^1$ The Bernard and Irene Schwartz Center for Biomedical Imaging (CBI)\\
  Department of Radiology, NYU Grossman School of Medicine, New York, United States of America \\[1.5mm]
  $^2$ The Center for Advanced Imaging Innovation and Research (CAI$^2$R),\\ 
  Department of Radiology, NYU Grossman School of Medicine, New York, United States of America \\[1.5mm]
  $^3$ Courant Institute of Mathematical Sciences,\\ New York University, New York, United States of America \\[2mm]
  {\tt\small \{ilias.giannakopoulos, marcelo.wustzibetti, patricia.johnson3\}@nyulangone.org} \\
  {\tt\small \{steven.baete, li.feng, riccardo.lattanzi\}@nyulangone.org} \quad {\tt\small sumit.chopra@nyu.edu}
}

\begin{document}
\maketitle

\begin{abstract}
Deep learning methods previously proposed to learn the optimal undersampling pattern in accelerated MRI rely on training a new network for different acquisition settings. We propose a framework that jointly learns the optimal undersampling pattern and the associated image reconstruction, conditioned on acquisition type and acceleration factor. Our proposed Conditional Learning\hyp based Optimization of the Undersampling PattErn (CLOUPE) transforms shared trainable sampling parameters through modulated fully connected layers to generate acquisition\hyp specific undersampling patterns. We also incorporate modulated convolutions (ModConv) into the end\hyp to\hyp end variational network (E2E VarNet), allowing also the reconstruction filters to adapt to the acquisition conditions. Furthermore, we extended E2E VarNet to support simultaneous multislice (SMS) reconstruction. We evaluated the framework on multicoil fastMRI knee and brain datasets at $4\times$ and $6\times$ in\hyp plane acceleration, with SMS factors of $1$ and $2$. CLOUPE combined with ModConv significantly outperformed seven comparison networks in pooled statistical analyses ($p<0.002$). At $12\times$ (SMS=2,in\hyp plane=6) acceleration, SSIM improved from $0.8948$ to $0.9012$ for knee and from $0.9379$ to $0.9455$ for brain. Qualitative comparisons showed improved preservation of lesion structure in brain FLAIR and anatomical details in knee MRI. The proposed framework enables joint sampling and reconstruction across different acquisition settings using a single model per anatomy, without requiring paired multi\hyp contrast data or scan\hyp dependent sampling decisions.
\end{abstract}

\section{Introduction}
\label{sec:introduction}

Unrolled neural networks have substantially advanced accelerated magnetic resonance imaging (MRI) by combining learned image regularization with data consistency derived from MRI acquisition physics \cite{hammernik2018varnet, sriram2020varnet}. However, concerns remain regarding their ability to accurately reconstruct abnormalities at acceleration factors above $4\times$ \cite{chen2026challenge, radmanesh2022limits, johnson2023deep}. Although architectural improvements to the learned denoisers have further enhanced reconstruction quality \cite{aggarwal2019modl, sriram2020varnet, giannakopoulos2024accelerated, eo2018kiki, singh2023emerging, lin2021artificial, arvinte2021deep}, they have not fully overcome the challenges of clinical reliability beyond $4\times$ with conventional undersampling patterns from the compressed sensing era \cite{lustig2007sparse, zibetti2025adjust}. Less attention has been devoted to optimizing the undersampling pattern itself, adapting reconstruction networks to the variability of acquisition conditions within training datasets, and incorporating undersampling strategies complementary to standard in\hyp plane accelerations, such as simultaneous multislice (SMS) sampling, \cite{breuer2005caipirinha, setsompop2012blipped, demirel2023signal, mostapha2025sms, huang2026sms}.

Reconstruction networks commonly use regular or variable\hyp density (VD) Cartesian sampling inherited from conventional parallel imaging  \cite{sodickson1997smash, pruessmann1999sense, griswold2002grappa} or compressed sensing \cite{lustig2007sparse}. Although well motivated for these methods, they have not been established as optimal for learned reconstruction. On the other hand, learned undersampling patterns \cite{zibetti2021bass, bahadir2020loupe, zhang2020multicoilloupe, aggarwal2020jmodl, zibetti2022alternating, xie2022puert} were shown to improve reconstruction with different degrees of improvement based on the specific imaged anatomy and acquisition settings, including image contrast and acceleration factor. In fact, contrast\hyp agnostic acquisitions remain fundamentally suboptimal due to sequence\hyp dependent k\hyp space energy distributions and point spread functions. Moreover, optimizing sampling patterns simultaneously for different acceleration factors and acquisition types requires model retraining and limits the benefits of sharing heterogeneous training data \cite{lin2023robustness}. A related challenge was highlighted by Bakker et al. \cite{bakker2022policies}, who found that a network trained to learn undersampling patterns from individual MRI measurements learned nearly identical sampling distributions across images. They suggested conditioning the reconstruction network on the sampling mask to better accommodate different undersampling patterns. Conditioning strategies \cite{perez2018film, huang2017arbitrary, moriakov2026conditional} allow neural networks to adapt their features or weights based on additional information. Importantly in MRI, acquisition type, field of view (FOV), desired acceleration, and other acquisition parameters are known before any $k$\hyp space data are acquired for a given scan, allowing such adaptation without requiring any initial measurements or acquisition\hyp time feedback \cite{pineda2020active, gautam2026suno}.

Building upon the end\hyp to\hyp end variational network (E2E VarNet) \cite{sriram2020varnet, muckley2021fastmri}, we developed a unified framework that jointly learns acquisition\hyp conditioned undersampling patterns and reconstruction within a single training procedure per anatomy. The complete implementation will be available at \url{https://github.com/IliasGiannakopoulosLab/VarNet} and our main contributions are: 


\begin{itemize}
    \item \textbf{Acquisition- and acceleration\hyp conditioned sampling.} We developed Conditional Learning\hyp based Optimization of the Undersampling PattErn (CLOUPE), a shared sampling network that mixes trainable parameters through condition\hyp modulated fully connected layers to generate acquisition- and acceleration\hyp specific 1D Cartesian undersampling patterns.

    \item \textbf{Acquisition- and acceleration\hyp conditioned reconstruction.} We incorporated modulated convolutions (ModConv) \cite{moriakov2026conditional} into E2E VarNet to adapt the reconstruction filters to image contrast and acceleration. By optimizing our proposed ModConv\hyp based E2E VarNet while using CLOUPE, sampling and reconstruction can be jointly adapted to the contrast and acceleration without requiring separately trained networks for each configuration.

    \item \textbf{SMS acceleration support.} We extended E2E VarNet operators to support SMS acceleration, enabling joint in\hyp plane acceleration and simultaneous multi\hyp slice acquisition.
\end{itemize}

\section{Related Work}
\label{sec:related}

\subsection{Simultaneous Multislice Reconstruction}
\label{sec:related_sms}

SMS accelerates MRI by simultaneously acquiring signals from multiple slices, which overlap in the measured $k$\hyp space and must be separated during reconstruction using controlled aliasing techniques \cite{breuer2005caipirinha, setsompop2012blipped, cauley2014interslice}. Recent learning approaches have incorporated SMS encoding into image reconstruction networks. Demirel et al. \cite{demirel2023signal} introduced a signal\hyp intensity\hyp informed encoding operator for physics\hyp guided reconstruction of highly accelerated myocardial perfusion MRI, using prescribed in\hyp plane undersampling. Huang et al. \cite{huang2026sms} developed a diffusion\hyp based method that reconstructs individual slices using learned image priors and SMS data consistency. Mostapha et al. \cite{mostapha2025sms} proposed an unrolled reconstruction network that jointly performs slice separation and in\hyp plane reconstruction, demonstrating combined SMS and parallel imaging acceleration in prospectively acquired knee MRI. These methods operate with predefined sampling patterns. Our proposed framework incorporates SMS encoding directly into E2E VarNet and jointly optimizes the in\hyp plane sampling and reconstruction, while conditioning them both to the acquisition settings and desired acceleration. 

\subsection{Learning MRI Sampling Patterns}
\label{sec:related_sampling}

\paragraph{Data-driven undersampling optimization.}
G\"ozc\"u et al. \cite{gozcu2018learning} introduced a data\hyp driven approach to optimize Cartesian sampling patterns by greedily selecting measurements that improve reconstruction performance on training data. BASS \cite{zibetti2021bass} accelerated this optimization by using reconstruction errors to guide the addition and removal of sampling locations. An alternating optimization approach \cite{zibetti2022alternating} combined BASS with variational\hyp network training, iteratively improving both the sampling pattern and reconstruction network. These methods demonstrated the benefits of optimizing sampling patterns for the reconstruction algorithm and training data, but they learn individual sampling patterns for prescribed acquisition settings rather than explicitly adapting them across multiple acquisition types and acceleration factors.

\paragraph{Differentiable sampling and reconstruction.}
Learning\hyp based Optimization of the Undersampling PattErn (LOUPE) \cite{bahadir2020loupe, zhang2020multicoilloupe} introduced differentiable sampling probabilities optimized jointly with image reconstruction. Deep probabilistic subsampling \cite{huijben2020dps} learns measurement subsets through differentiable probabilistic selection, while Xue et al. \cite{xue2022probabilistic} jointly optimized sampling probabilities across both $k$\hyp space dimensions and image reconstruction. PUERT \cite{xie2022puert} combines probabilistic binary sampling with an unrolled reconstruction network and uses greedy binarization to select exactly the prescribed number of sampling locations during testing. J\hyp MoDL \cite{aggarwal2020jmodl} jointly optimizes continuous sampling locations and multicoil reconstruction. ProM \cite{weber2024prom} uses task\hyp specific probabilistic mask optimization with explicit sampling\hyp budget constraints. In contrast, our network learns distinct sampling distributions for each input image contrast and acceleration factor.

\paragraph{Multi-contrast acquisition design.}
Several methods optimize sampling patterns by exploiting complementary information across image contrasts. Seo et al. \cite{seo2022multicontrast} jointly optimized separate sampling patterns for multiple contrasts and reconstructed them together. Wang et al. \cite{wang2022cartesian} investigated joint sampling and reconstruction for both single- and multi\hyp contrast MRI, while Yang et al. \cite{yang2023complementary} optimized sampling for a target contrast using information from an already acquired reference contrast. Lei et al. \cite{lei2024dual} combined sampling optimization with dual\hyp domain reconstruction using complementary contrast information, and Lai et al. \cite{lai2026multicontrast} jointly optimized one- or two\hyp dimensional sampling patterns with a multi\hyp contrast reconstruction network. These approaches exploit shared anatomical information across paired acquisitions or rely on an additional reference contrast. Differently, our framework reconstructs each acquisition independently, without requiring paired data or a companion contrast, while adapting both sampling and reconstruction to contrast and acceleration.

\paragraph{Continuous sampling and trajectory optimization.}
Several methods have extended joint sampling and reconstruction optimization to continuous, non\hyp Cartesian $k$\hyp space trajectories. PILOT \cite{weiss2021pilot} incorporates MRI hardware constraints, BJORK \cite{wang2022bjork} parameterizes trajectories using B\hyp splines, and Peng et al. \cite{peng2022cvpr} employ a physics\hyp informed neural trajectory model. Similarly, AutoSamp \cite{alkan2025autosamp} optimizes continuous sampling locations using variational information maximization. These approaches expand the acquisition design space, but optimizing continuous trajectories or sampling locations does not directly produce protocol\hyp conditioned patterns with fixed\hyp count budget on an existing Cartesian phase encoding grid. Our framework addresses this setting while preserving fully sampled readout lines along with the autocalibration signal (ACS) region.

\paragraph{Scan-adaptive acquisition.}
Scan\hyp adaptive methods select $k$\hyp space measurements using information acquired from the current subject. Several approaches use sequential acquisition policies based on reinforcement learning or probabilistic selection \cite{zhang2019active, pineda2020active, vangorp2021active, bakker2022policies, xu2026brain}, while SUNO \cite{gautam2026suno} selects a pre\hyp optimized sampling pattern using initial low\hyp frequency measurements. Although these methods enable subject\hyp specific sampling, their integration into clinical scanners can be challenging due to real\hyp time decision requirements, sequence timing, and constraints on phase encoding gradient transitions and view ordering. Our approach generates acquisition\hyp specific masks directly from protocol parameters known before scanning, allowing the complete sampling pattern and acquisition order to be determined in advance.

\paragraph{Conditioning sampling and reconstruction.}
Bakker et al. \cite{bakker2022policies} suggested conditioning reconstruction networks to better accommodate varying sampling patterns. Moriakov et al. \cite{moriakov2026conditional} demonstrated that modulated convolutions can adapt reconstruction weights to different acquisition parameters. Building on this approach, we incorporated modulated convolutions into E2E VarNet and extended weight modulation to a fully connected layer of the proposed CLOUPE sampling network. This enables joint optimization of acquisition\hyp conditioned undersampling and reconstruction, rather than adapting reconstruction alone to prescribed undersampling patterns.

\begin{figure*}[t]
	\centering
	\includegraphics[width=0.99\textwidth, trim=0 0 0 0, clip]{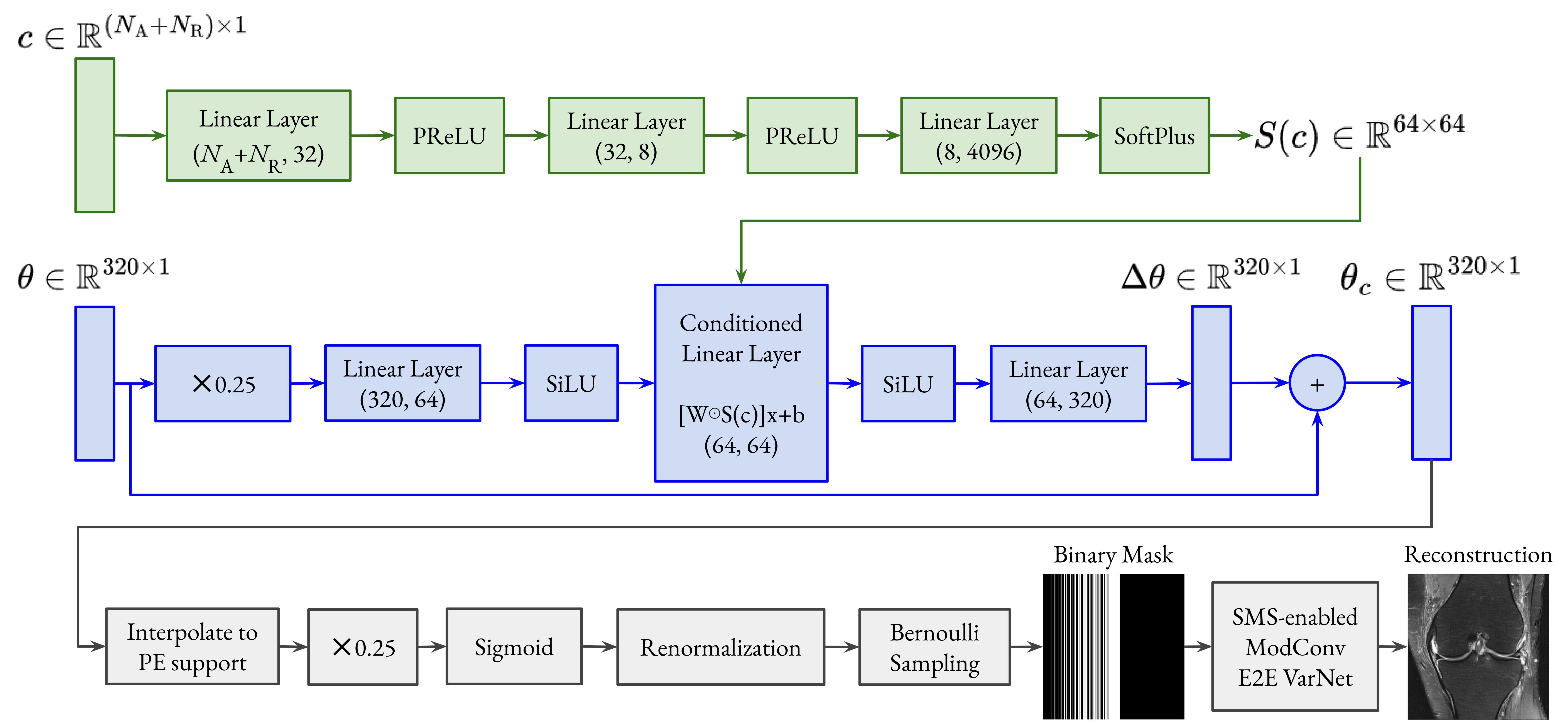}
	\caption{Schematic of the proposed CLOUPE sampling architecture and its integration with the SMS\hyp enabled ModConv\hyp based E2E VarNet. The upper branch (green) generates acquisition- and acceleration\hyp dependent scaling coefficients. The middle branch (blue) uses these coefficients to transform shared trainable sampling parameters into a conditioned sampling profile. The bottom branch (gray) converts this profile into a binary Cartesian mask, which is used for image reconstruction.}\label{fig:cloupe}
\end{figure*}

\section{Proposed Method}
\label{sec:method}

Our framework extends E2E VarNet by incorporating SMS encoding, acquisition\hyp conditioned reconstruction, and acquisition\hyp conditioned Cartesian sampling. We extended the forward and adjoint operators to support SMS reconstruction, incorporated ModConv \cite{moriakov2026conditional} into the reconstruction U\hyp Nets, and developed CLOUPE to generate undersampling patterns conditioned on acquisition type and acceleration. The sampling and reconstruction networks are optimized jointly using SSIM \cite{wang2004ssim} as the reconstruction loss. Separate models are trained for knee and brain, with parameters shared across acquisition types, in\hyp plane accelerations, and SMS factors within each anatomy.

\subsection{Simultaneous Multislice Encoding}
\label{sec:method_sms}

Simultaneous multislice (SMS) imaging accelerates MRI by exciting and acquiring multiple slices simultaneously rather than sequentially. During acquisition, each receiver coil measures the combined signal from all excited slices, resulting in superimposed measurements commonly referred to as collapsed data. Consequently, the reconstruction framework must separate the contributions of individual slices from the same measurements. Controlled aliasing techniques, such as CAIPIRINHA \cite{breuer2005caipirinha, setsompop2012blipped}, facilitate this separation by introducing relative spatial shifts between the overlapping slices. These shifts allow the distinct spatial sensitivities of the receiver coils to better distinguish the individual slice contributions.

Let $\mathbf{x}=\{\mathbf{x}_m\}_{m=0}^{M-1}$ denote a stack of $M$ simultaneously excited complex\hyp valued slices, and let $\mathbf{s}_{c,m}$ be the sensitivity of receiver coil $c$ for slice $m$. With a unitary two\hyp dimensional Fourier transform $\mathcal{F}$, the $k$\hyp space signal of each slice before superposition is $\mathcal{F}(\mathbf{s}_{c,m}\odot\mathbf{x}_m)$, where $\odot$ denotes elementwise multiplication. The controlled spatial shifts are introduced through slice\hyp dependent phase factors $\phi_m(q)=\exp\!\left(-\mathrm{i}\,2\pi m q/M\right)$, where $q$ is the integer phase encoding index. By the Fourier shift property, these phase factors shift the overlapping slice contributions relative to one another by $\mathrm{FOV}/M$ along the phase encoding direction. The resulting collapsed multicoil encoding operator and its adjoint are defined as
\begin{align}
[\mathcal{A}_{\phi}\mathbf{x}]_c
&=\sum_{m=0}^{M-1}\phi_m\odot
\mathcal{F}(\mathbf{s}_{c,m}\odot\mathbf{x}_m),
\label{eq:sms_forward}\\
[\mathcal{A}_{\phi}^{H}\mathbf{v}]_m
&=\sum_c\mathbf{s}_{c,m}^{*}\odot
\mathcal{F}^{H}(\phi_m^{*}\odot\mathbf{v}_c),
\label{eq:sms_adjoint}
\end{align}
where $*$ denotes complex conjugation. Given a binary phase encoding mask $\mathbf{\Omega}$, broadcast across readout positions and coils, the acquired measurements are $\mathbf{y}^{(0)}=\mathbf{\Omega}\odot(\mathcal{A}_{\phi}\mathbf{x}+\boldsymbol{\eta})$, where $\boldsymbol{\eta}$ denotes measurement noise. For $M=1$, these operators reduce to conventional multicoil encoding and sensitivity\hyp based coil combination (\textit{extend} and \textit{reduce} operators in E2E VarNet \cite{sriram2020varnet}).

E2E VarNet \cite{sriram2020varnet} iteratively refines multicoil $k$\hyp space through a series of cascades, each combining data consistency with a U\hyp Net for image denoising. We extended its encoding operations using $\mathcal{A}_{\phi}$ and $\mathcal{A}_{\phi}^{H}$ to support SMS reconstruction directly from collapsed $k$\hyp space measurements. Each cascade $t$ updates the current $k$\hyp space estimate $\mathbf{y}^{(t)}$, initialized with the acquired measurements $\mathbf{y}^{(0)}$, as
\begin{equation}
\begin{aligned}
\mathbf{y}^{(t+1)} &= \mathbf{y}^{(t)}
-\lambda_t\bigl(\mathbf{\Omega}\odot\mathbf{y}^{(t)}-\mathbf{y}^{(0)}\bigr)\nonumber - \\
&\mathcal{A}_{\phi}\mathcal{P}^{-1}
\mathcal{R}_{\vartheta_t}\!\left(\mathcal{P}\left(\mathcal{A}_{\phi}^{H}\mathbf{y}^{(t)}\right)\right),
\label{eq:varnet_update}
\end{aligned}
\end{equation}
where $\lambda_t$ is the trainable data\hyp consistency weight and $\mathcal{R}_{\vartheta_t}$ is the U\hyp Net estimating an image\hyp regularization gradient. The operator $\mathcal{P}$ folds the SMS slice dimension into the batch dimension, allowing the U\hyp Net to process all slices as separate batch elements using shared weights, while $\mathcal{P}^{-1}$ restores the original dimensions. Each cascade has its own U\hyp Net, with parameters shared across slices and acquisition settings. Thus, slice separation and in\hyp plane reconstruction are performed jointly within each cascade. The final stack of magnitude images is obtained as $|\mathcal{A}_{\phi}^{H}\mathbf{y}^{(T)}|$. Coil\hyp sensitivity maps were estimated from ACS data using a U\hyp Net, following the original E2E VarNet implementation \cite{sriram2020varnet}. For SMS, slice\hyp specific sensitivity maps were estimated from separate slice\hyp resolved ACS data, following standard SMS calibration practice.

\subsection{Acquisition-Conditioned Reconstruction}
\label{sec:method_modconv}

Modulated convolutions (ModConv) \cite{moriakov2026conditional} adapt convolutional weights using a conditioning vector $\mathbf{z}$. For each layer $\ell$, a small fully connected network maps $\mathbf{z}$ to positive scaling coefficients $\mathbf{S}_{\ell}(\mathbf{z})$, which modify the convolution kernels as
\begin{equation}
[\mathbf{W}_{\ell}^{\mathrm{mod}}]_{o,i,u,v}
=
[\mathbf{W}_{\ell}]_{o,i,u,v}
[\mathbf{S}_{\ell}(\mathbf{z})]_{o,i},
\label{eq:modconv}
\end{equation}
where $(o,i)$ denotes the output\hyp input channel pair and $(u,v)$ the spatial kernel position. Each coefficient is shared across the corresponding spatial kernel.

We replaced the convolution operators in the E2E VarNet reconstruction U\hyp Nets, including transposed convolutions, with their weight\hyp modulated counterparts. Our conditioning vector contains the acquisition type, effective acceleration, and ACS fraction:
\begin{equation}
\mathbf{z}
=
\left[
\log\left(N/n_{\mathrm{R}}\right),
\log\left(100 n_{\mathrm{ACS}}/ N\right),
\operatorname{onehot}(a)
\right],
\label{eq:recon_condition}
\end{equation}
where $a$ denotes the acquisition type, $N$ the number of phase encoding positions within the valid acquisition support, $n_{\mathrm{R}}$ the number of sampled lines, and $n_{\mathrm{ACS}}$ the number of ACS lines. Each layer uses a separate modulation network with two hidden layers of widths $32$ and $8$, PReLU activations \cite{he2015delving}, and a final Softplus to produce positive scaling coefficients for each input\hyp output channel pair (Fig. S1). The SMS factor was not included in $\mathbf{z}$ because the U\hyp Nets process individual slices by folding them to the batch dimension using $\mathcal{P}$. The sensitivity estimation U\hyp Net remained unconditioned, as the underlying coil sensitivities do not depend on the in\hyp plane acceleration factor or image contrast.

\subsection{CLOUPE: Acquisition-Conditioned Sampling}
\label{sec:method_sampling}

LOUPE \cite{bahadir2020loupe} learns sampling probabilities by jointly optimizing trainable sampling parameters with image reconstruction. We extended this formulation by introducing CLOUPE, which generates acquisition- and acceleration\hyp specific sampling profiles through a shared conditional network. Instead of learning independent sampling parameters for each acquisition setting, CLOUPE transforms a shared trainable vector $\boldsymbol{\theta}\in\mathbb{R}^{L}$, where $L$ denotes the number of sampling parameters defined on a reference phase encoding grid ($L=320$ in our experiments). The acquisition type $a$ and prescribed in\hyp plane acceleration $R$ are encoded into a conditioning vector $\mathbf{c}=\left[\operatorname{onehot}(a),\operatorname{onehot}(R)\right]$, where the onehot encodings identify the acquisition type and acceleration factor among those used during training. Following the weight\hyp modulation principle introduced above, the conditioning vector $\mathbf{c}$ is passed through a modulation network consisting of three fully connected layers with output dimensions $32$, $8$, and $64^2$, using PReLU activations and a final Softplus. The output $\mathbf{S}(\mathbf{c})\in\mathbb{R}^{64\times64}$ contains positive scaling coefficients that modulate the weights of an intermediate layer in the sampling network (Fig.~\ref{fig:cloupe}).

The sampling parameters are transformed through three fully connected layers, with the intermediate layer conditioned on $\mathbf{c}$:
\begin{equation}
\begin{aligned}
\mathbf{h}_1 &= \sigma\!\left(\mathbf{W}_1(\gamma\boldsymbol{\theta})+\mathbf{d}_1\right),\\
\mathbf{h}_2 &= \sigma\!\left(
[\mathbf{W}_2\odot\mathbf{S}(\mathbf{c})]\mathbf{h}_1+\mathbf{d}_2\right),\\
\boldsymbol{\theta}_{\mathbf{c}} &= \boldsymbol{\theta}+\mathbf{W}_3\mathbf{h}_2+\mathbf{d}_3,
\end{aligned}
\label{eq:cloupe_logits}
\end{equation}
where $\mathbf{W}_1$, $\mathbf{W}_2$, and $\mathbf{W}_3$ are trainable weight matrices, $\mathbf{d}_1$, $\mathbf{d}_2$, and $\mathbf{d}_3$ their biases, $\sigma$ the sigmoid linear unit (SiLU), and $\gamma=0.25$ the scaling factor at the network input. The three layers have dimensions $L\rightarrow64\rightarrow64\rightarrow L$, producing the conditioned sampling logits $\boldsymbol{\theta}_{\mathbf{c}}$. Unlike LOUPE~\cite{bahadir2020loupe}, which directly optimizes individual sampling parameters, CLOUPE uses dense transformations to share information across the sampling profile. The residual connection preserves a common base profile while enabling acquisition\hyp specific adaptations. The output layer is initialized to zero, so all sampling profiles initially coincide with $\boldsymbol{\theta}$ and progressively specialize during joint training.

The resulting logits are linearly interpolated to the valid phase encoding support and converted into sampling probabilities using a sigmoid with slope $0.25$, as in LOUPE. This allows the same learned parameters to accommodate different phase encoding dimensions. The central ACS region is always fully sampled, while positions outside the valid support remain zero. We rescale the remaining probabilities to satisfy the prescribed expected sampling budget:
\begin{equation}
\sum_{j\notin\mathrm{ACS}}p_j=B-n_{\mathrm{ACS}},
\label{eq:budget}
\end{equation}
where $B$ is the target expected number of sampled lines for the prescribed acceleration factor. Specifically, letting $\mu$ denote the mean of the original probabilities outside the ACS region and $\rho=(B-n_{\mathrm{ACS}})/(N-n_{\mathrm{ACS}})$ the target mean, we use $p_j\leftarrow(\rho/\mu)p_j$ when $\mu>\rho$, and $p_j\leftarrow1-[(1-\rho)/(1-\mu)](1-p_j)$ otherwise.

\paragraph{Binary masks for training and acquisition.}
During training, non\hyp ACS lines are drawn independently as $M_j\sim\operatorname{Bernoulli}(p_j)$, with a straight\hyp through estimator propagating gradients through the binary decisions. The sampling budget is satisfied in expectation. During validation and testing, a fixed random stream generates Bernoulli draws until the first realization containing exactly $\operatorname{round}(B)$ sampled lines is obtained. This produces a deterministic, fixed\hyp count mask. For fixed trained weights, sampling seed, acquisition type, acceleration, and phase encoding geometry, the generated sampling pattern is reproducible across cases. The same in\hyp plane sampling pattern is used across SMS factors.

\subsection{Joint Optimization}
\label{sec:method_training}

We jointly optimized the reconstruction parameters $\vartheta$ and CLOUPE sampling parameters $\psi$ using the structural similarity index measure (SSIM) \cite{wang2004ssim}. For reference magnitude images $\mathbf{r}_m$ and reconstructed images $\widehat{\mathbf{x}}_m(\vartheta,\psi)$, the loss for each training example is
\begin{equation}
\mathcal{L}(\vartheta,\psi)=
\frac{1}{M}\sum_{m=0}^{M-1}
\left(1-\operatorname{SSIM}
(\widehat{\mathbf{x}}_m,\mathbf{r}_m)\right),
\label{eq:joint_loss}
\end{equation}
where $M$ is the SMS factor. During training, CLOUPE generates binary masks from its learned sampling probabilities, and the reconstruction loss is backpropagated through both networks using the straight\hyp through estimator described above.

To balance the sampling gradients across SMS factors, we scaled the gradient propagated to the sampling mask by $1/M$, without modifying the forward calculation. Training consisted of eight epochs of joint optimization, followed by five epochs with the sampling network frozen and the reconstruction network refined using deterministic, fixed\hyp count masks. Checkpoints were selected based on validation SSIM.

\begin{table}[t]
    \centering
    \caption{Mean SSIM on the fastMRI knee and brain test sets for different in\hyp plane and SMS acceleration factors. Each sampling strategy is evaluated with standard convolutions (Conv) and modulated convolutions (ModConv)\hyp based E2E VarNet. Bold indicates the highest SSIM for each configuration.}
    \label{tab:main_ssim}
    \setlength{\tabcolsep}{3pt}
    \begin{tabular}{@{}llcccc@{}}
        \toprule
        Sampling & Recon. & $4\times1$ & $4\times2$ & $6\times1$ & $6\times2$ \\
        \midrule
        \multicolumn{6}{@{}l}{\textit{Knee}} \\
        Equispaced & ModConv & 0.9230 & 0.9103 & 0.9078 & 0.8959 \\
                   & Conv    & 0.9225 & 0.9089 & 0.9074 & 0.8948 \\
        VD         & ModConv & 0.9224 & 0.9121 & 0.9094 & 0.8996 \\
                   & Conv    & 0.9222 & 0.9118 & 0.9090 & 0.8991 \\
        LOUPE      & ModConv & 0.9231 & 0.9118 & 0.9116 & \textbf{0.9013} \\
                   & Conv    & 0.9227 & 0.9108 & 0.9108 & 0.9001 \\
        CLOUPE     & ModConv & \textbf{0.9244} & \textbf{0.9124} & \textbf{0.9120} & 0.9012 \\
                   & Conv    & 0.9221 & 0.9105 & 0.9104 & 0.8994 \\
        \midrule
        \multicolumn{6}{@{}l}{\textit{Brain}} \\
        Equispaced & ModConv & 0.9565 & 0.9492 & 0.9484 & 0.9407 \\
                   & Conv    & 0.9549 & 0.9468 & 0.9463 & 0.9379 \\
        VD         & ModConv & 0.9562 & 0.9504 & 0.9495 & 0.9432 \\
                   & Conv    & 0.9549 & 0.9485 & 0.9479 & 0.9410 \\
        LOUPE      & ModConv & 0.9562 & 0.9505 & 0.9503 & 0.9446 \\
                   & Conv    & 0.9548 & 0.9485 & 0.9486 & 0.9422 \\
        CLOUPE     & ModConv & \textbf{0.9571} & \textbf{0.9518} & \textbf{0.9508} & \textbf{0.9455} \\
                   & Conv    & 0.9548 & 0.9486 & 0.9487 & 0.9425 \\
        \bottomrule
    \end{tabular}
\end{table}

\section{Experiments and Results}
\label{sec:experiments}

\subsection{Experimental Setup}
\label{sec:experimental_setup}

\paragraph{Datasets and acquisition configurations.}
We used the multicoil fastMRI knee and brain datasets \cite{knoll2020fastmri, muckley2021fastmri}. Knee included unpaired coronal PD (485, 25, 54) and PDFS (488, 25, 45) acquisitions types, while brain included unpaired axial T1w (248, 46, 29), pre\hyp contrast T1w (250, 38, 36), post\hyp contrast T1w (949, 144, 122), T2w (2678, 408, 322), and FLAIR (344, 53, 49). Numbers indicate training, validation, and test volumes, respectively. Separate models were trained for each anatomy using all corresponding acquisition types. We evaluated four acceleration combinations (in\hyp plane $\times$ SMS): $4\times1$, $4\times2$, $6\times1$, and $6\times2$. The central $8\%$ and $6\%$ of phase encoding lines were fully sampled for ACS at $4\times$ and $6\times$ in\hyp plane acceleration, respectively. For SMS2, we paired slices approximately halfway apart within each volume. For volumes containing an odd number of slices, the middle slice was included in two pairs. Duplicate reconstructions were retained only once during validation and testing. 

\begin{figure}[t]
    \centering
    \includegraphics[width=\columnwidth]{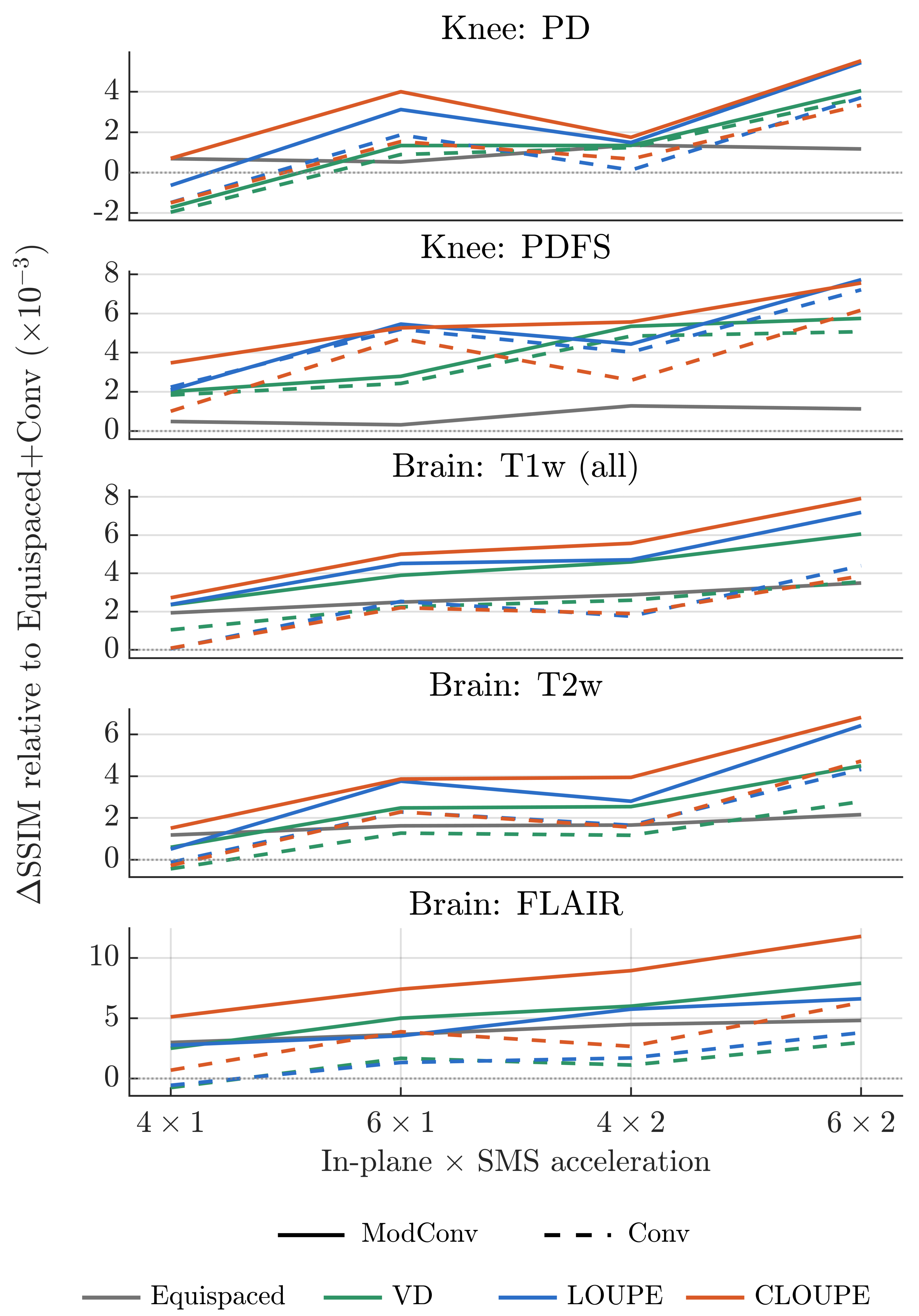}
    \caption{SSIM differences relative to the baseline E2E VarNet with equispaced sampling and standard convolutions. Results are shown for (from top to bottom) PD, PDFS, T1w combining non\hyp contrast, pre\hyp contrast, and post\hyp contrast acquisitions, T2w, and FLAIR. Colors distinguish sampling strategies, while solid and dashed lines represent ModConv and standard convolutions, respectively. Differences are expressed in units of $10^{-3}$, and vertical scales vary across panels for enhanced visualization.}
    \label{fig:per_contrast}
\end{figure}

\paragraph{Sampling ablations.}
We compared four 1D Cartesian sampling strategies, all retaining a fully sampled central ACS region: equispaced, which samples outer phase encoding lines at approximately uniform intervals adjusted to achieve the prescribed acceleration, Gaussian variable density (VD) ($\sigma=0.4$), LOUPE \cite{bahadir2020loupe}, and CLOUPE. To enable training across multiple accelerations, we adapted LOUPE to learn a separate sampling\hyp probability vector for each acceleration within a single training procedure, shared across acquisition types. In contrast, CLOUPE generated sampling profiles conditioned on both acquisition type and acceleration. Both learned approaches used identical sampling constraints, probability rescaling, and binary\hyp mask generation procedures. Each sampling strategy was combined with E2E VarNet using either standard convolutions (Conv) or ModConv \cite{moriakov2026conditional}, yielding eight models per anatomy. The E2E VarNet followed the architecture in~\cite{giannakopoulos2026pixelwise}. These combinations allowed us to evaluate sampling optimization and reconstruction conditioning independently and jointly within the same SMS\hyp enabled reconstruction architecture. The fixed and optimized sampling patterns are shown in Fig. \ref{fig:supp_masks} for $4\times$ in\hyp plane acceleration for the knee as a representative case. Both learned approaches favor asymmetric sampling, with CLOUPE concentrating nearly all non\hyp ACS lines on one side of $k$\hyp space. This resembles the partial\hyp Fourier\hyp like patterns previously observed with BASS~\cite{zibetti2022alternating}. 

\begin{table}[t]
    \centering
    \caption{Paired SSIM differences between CLOUPE+ModConv and seven comparison networks, averaged across the four acceleration configurations. Positive differences favor CLOUPE+ModConv. Values are mean differences with 95\% bootstrap confidence intervals (CI). All comparisons were significant after Holm correction (adjusted $p<0.002$).}
    \label{tab:paired_ssim}
    \setlength{\tabcolsep}{3pt}
    \begin{tabular*}{\columnwidth}{@{\extracolsep{\fill}}lcc@{}}
        \toprule
        Baseline & $\Delta$SSIM & 95\% CI \\
        \midrule
        \multicolumn{3}{@{}l}{\textit{Knee}} \\
        Equispaced+Conv & 0.00412 & [0.00336, 0.00479] \\
        Equispaced+ModConv & 0.00325 & [0.00242, 0.00397] \\
        VD+Conv & 0.00198 & [0.00135, 0.00247] \\
        VD+ModConv & 0.00163 & [0.00105, 0.00209] \\
        LOUPE+Conv & 0.00142 & [0.00111, 0.00176] \\
        LOUPE+ModConv & 0.00059 & [0.00025, 0.00094] \\
        CLOUPE+Conv & 0.00192 & [0.00131, 0.00238] \\
        \midrule
        \multicolumn{3}{@{}l}{\textit{Brain}} \\
        Equispaced+Conv & 0.00483 & [0.00454, 0.00516] \\
        Equispaced+ModConv & 0.00262 & [0.00240, 0.00285] \\
        VD+Conv & 0.00324 & [0.00304, 0.00345] \\
        VD+ModConv & 0.00149 & [0.00137, 0.00161] \\
        LOUPE+Conv & 0.00279 & [0.00260, 0.00300] \\
        LOUPE+ModConv & 0.00091 & [0.00078, 0.00106] \\
        CLOUPE+Conv & 0.00266 & [0.00250, 0.00286] \\
        \bottomrule
    \end{tabular*}
\end{table}

\paragraph{Training and evaluation.}
All models were trained using Adam. The reconstruction learning rate was linearly increased from $6.7\times10^{-4}$ to $2\times10^{-3}$ over 1,000 steps, then reduced by $20\%$ every 30,000 steps. Learned sampling parameters used a constant learning rate of $2\times10^{-3}$ during joint training and were subsequently frozen. Training included both in\hyp plane acceleration factors and SMS configurations. Checkpoints were selected based on validation SSIM. Training required approximately 2\hyp 3 days per knee model and 4\hyp 5 days per brain model using four NVIDIA A100 GPUs (80 GB each). Testing required approximately 10\hyp 15 minutes per acceleration on a single GPU. Reconstruction metrics were computed with SSIM and PSNR averaged across slices within each volume.

\subsection{Quantitative Results}
\label{sec:quantitative_results}

\paragraph{Overall reconstruction performance.} Table \ref{tab:main_ssim} compares the eight networks across the four accelerations. CLOUPE+ModConv consistently improved reconstruction quality over the conventional E2E VarNet baseline with equispaced sampling \cite{sriram2020varnet}, with larger gains at higher acceleration factors. At $6\times2$ acceleration, SSIM increased by $0.71\%$ for knee and by $0.81\%$ for brain. The corresponding PSNR improvements were $0.62$ dB for knee and $1.10$ dB for brain (Table \ref{tab:supp_psnr} ). ModConv\hyp based networks further improved SSIM across all sampling strategies and accelerations compared with conventional convolution\hyp based networks.

\paragraph{Per-contrast comparison.}
Figure \ref{fig:per_contrast} shows the SSIM improvements over the baseline E2E VarNet with equispaced sampling across the different acquisition types. Our proposed CLOUPE+ModConv generally achieved the largest improvements, particularly at $6\times2$ acceleration. The strongest gains were observed for FLAIR, exceeding 0.01 SSIM gain at $6\times2$. Notably, FLAIR is underrepresented in the training dataset, and both acquisition\hyp conditioned sampling and ModConv contributed to its improvement. These findings suggest that jointly adapting sampling and reconstruction may be particularly beneficial for less\hyp represented acquisition types within heterogeneous training datasets.

\begin{figure*}[t]
	\centering
	\includegraphics[width=0.95\textwidth, trim=0 0 0 0, clip]{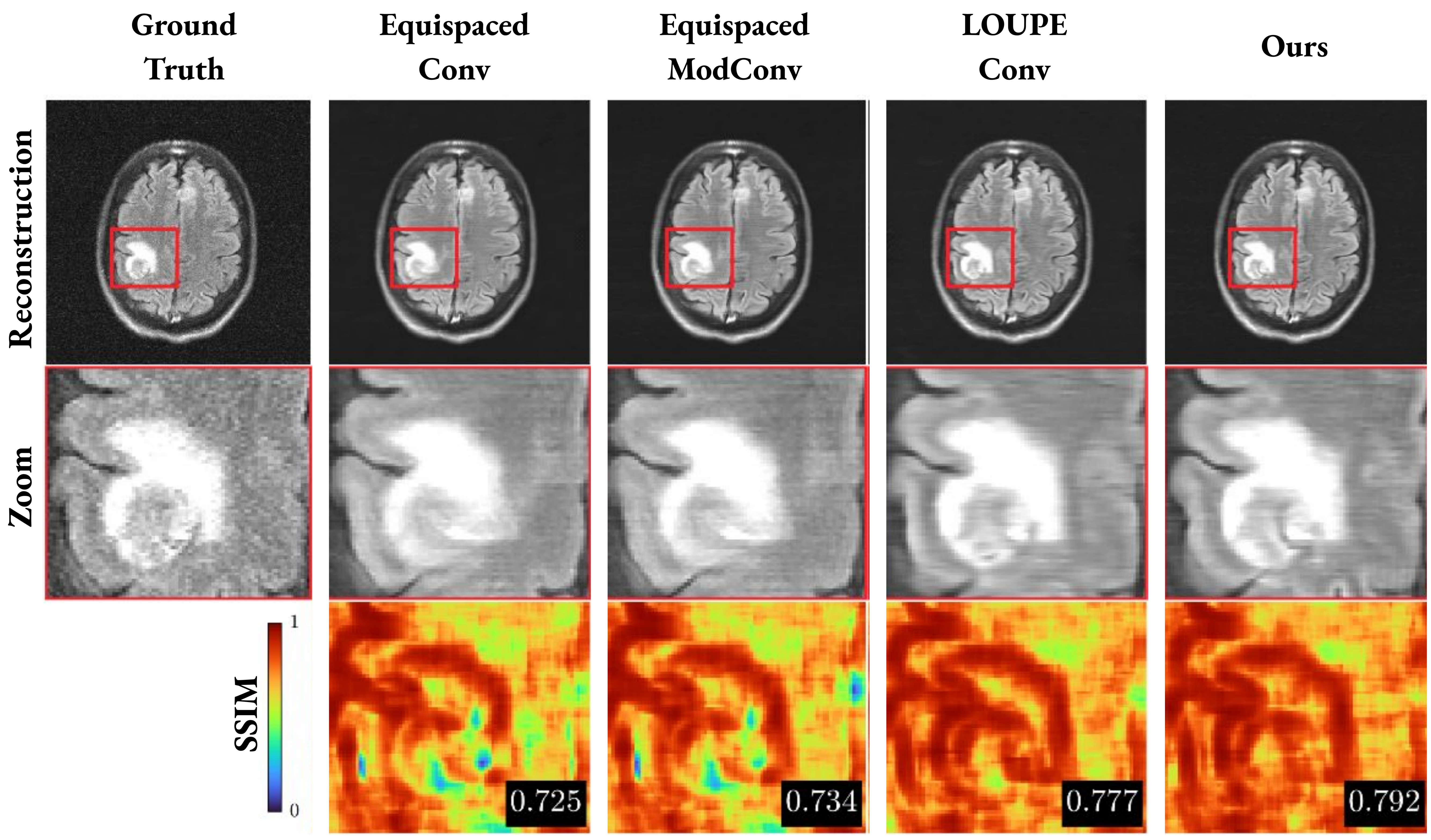}
	\caption{Qualitative comparison of brain FLAIR reconstructions at $6\times 2$. The magnified region highlights a large hyperintense lesion with heterogeneous internal structure. Conventional E2E VarNet with equispaced sampling produces substantial blurring within the lesion, obscuring internal contrast and structural boundaries. The proposed CLOUPE with ModConv (Ours) better preserves the heterogeneous lesion appearance and the distinction between its hyperintense periphery and lower\hyp intensity center. The bottom row shows the corresponding local SSIM maps, with mean values over the zoomed region.}\label{fig:qual_comp}
\end{figure*}

\paragraph{Statistical comparison.} Table \ref{tab:paired_ssim} compares the proposed CLOUPE+ModConv against the seven other network configurations using paired volume\hyp level SSIM, averaged across the four acceleration configurations. Statistical significance was evaluated using paired permutation tests with $10,000$ permutations, while $95\%$ confidence intervals (CI) were estimated using $5,000$ paired bootstrap samples. The resulting $p$\hyp values were adjusted across the $14$ comparisons using the Holm procedure \cite{holm1979simple}. Compared with the baseline E2E VarNet using equispaced sampling \cite{sriram2020varnet}, CLOUPE+ModConv achieved mean SSIM improvements of $0.00412$ for knee and $0.00483$ for brain. Improvements over all seven comparison networks were statistically significant for both anatomies (adjusted $p<0.002$).

\subsection{Qualitative Results}
\label{sec:qualitative_results}

We compared the baseline E2E VarNet with equispaced sampling as in \cite{sriram2020varnet}, the ModConv conditioning approach in \cite{moriakov2026conditional} adapted to E2E VarNet with equispaced sampling, LOUPE\hyp based sampling with standard convolutions as in \cite{zhang2020multicoilloupe}, and the proposed complete CLOUPE+ModConv framework. All configurations use the same SMS\hyp enabled E2E VarNet backbone for a fair comparison. Figure \ref{fig:qual_comp} shows a representative brain FLAIR reconstruction at $6\times2$ acceleration, highlighting a large hyperintense lesion with heterogeneous internal structure. Conventional E2E VarNet substantially blurs the lesion, obscuring its internal contrast and boundaries. ModConv alone provides limited improvement, whereas LOUPE better preserves the lesion structure. The proposed method further improves the delineation of the hyperintense periphery and lower\hyp intensity center, more closely reproducing the heterogeneous appearance of the reference. Regional SSIM increases from $0.725$ for conventional E2E VarNet to $0.792$ for our approach, compared with $0.734$ for Equispaced+ModConv and $0.777$ for LOUPE+Conv. Additional comparisons at $6\times2$ acceleration are provided in Figs. \ref{fig:supp_brain} and \ref{fig:supp_knee}, illustrating that improvements in overall reconstruction performance can be accompanied by substantially larger differences within selected anatomical regions.

\section{Conclusion and Limitations}
\label{sec:conclusion}

We developed a framework for accelerated MRI reconstruction that jointly learns optimal Cartesian undersampling patterns and the reconstruction network. CLOUPE generates undersampling patterns based on image contrast and acceleration factor, while ModConv adapts E2E VarNet used for image reconstruction to the same conditions. We further extended E2E VarNet to support SMS acquisitions. On the fastMRI knee and brain datasets, the proposed approach significantly outperformed all seven comparison networks in the pooled statistical analysis. At $6\times2$ acceleration, SSIM improved by $0.71\%$ for knee and by $0.81\%$ for brain, with particularly large improvements for FLAIR. Although these SSIM gains are numerically modest, previous work demonstrated improved neuroradiologist\hyp rated brain image quality with considerably smaller SSIM differences \cite{giannakopoulos2024accelerated}. Importantly, our approach adapts sampling and reconstruction across different acquisition settings using a single model per anatomy, without requiring paired multi\hyp contrast data, separate training for each acquisition configuration, or scan\hyp dependent sampling decisions. The framework could be extended to jointly train across multiple anatomies by incorporating anatomy labels and additional acquisition metadata (TR, TE, and TI values or hardware \& scanner specifications) into the conditioning. 

A limitation is our use of SSIM to optimize sampling and reconstruction. Although widely used to assess reconstruction quality, SSIM does not necessarily reflect radiologists' assessments of image quality \cite{kastryulin2023image}, and undersampling patterns that maximize SSIM may not be optimal for preserving specific pathologies \cite{razumov2023optimal}. Future work will therefore investigate pathology\hyp aware objectives. Another limitation is that SMS data were simulated retrospectively because suitable raw SMS datasets were not available. Our framework can learn distinct sampling patterns and reconstruction weights for different orientations of the same contrast because they are assigned different acquisition labels $a$. However, training and evaluation were limited to coronal knee and axial brain acquisitions due to fastMRI data availability.

\section*{LLM Usage Statement}
OpenAI's ChatGPT was used to assist with manuscript text refinement, literature exploration, and the development of code for statistical analysis and figure generation. All resulting content and analyses were reviewed and verified by the authors, who retain full responsibility for the work.

\begingroup

\edef\savedfigurecounter{\arabic{figure}}
\edef\savedtablecounter{\arabic{table}}
\edef\savedsectioncounter{\arabic{section}}

\setcounter{figure}{0}
\renewcommand{\thefigure}{S\arabic{figure}}
\renewcommand{\theHfigure}{supp.fig.\arabic{figure}}

\setcounter{table}{0}
\renewcommand{\thetable}{S\arabic{table}}
\renewcommand{\theHtable}{supp.tab.\arabic{table}}

\setcounter{section}{0}
\renewcommand{\thesection}{\Alph{section}}
\renewcommand{\theHsection}{supp.sec.\arabic{section}}

\clearpage
\setcounter{page}{1}
\maketitlesupplementary

\begin{figure}[t]
    \centering
    \includegraphics[width=0.92\columnwidth]{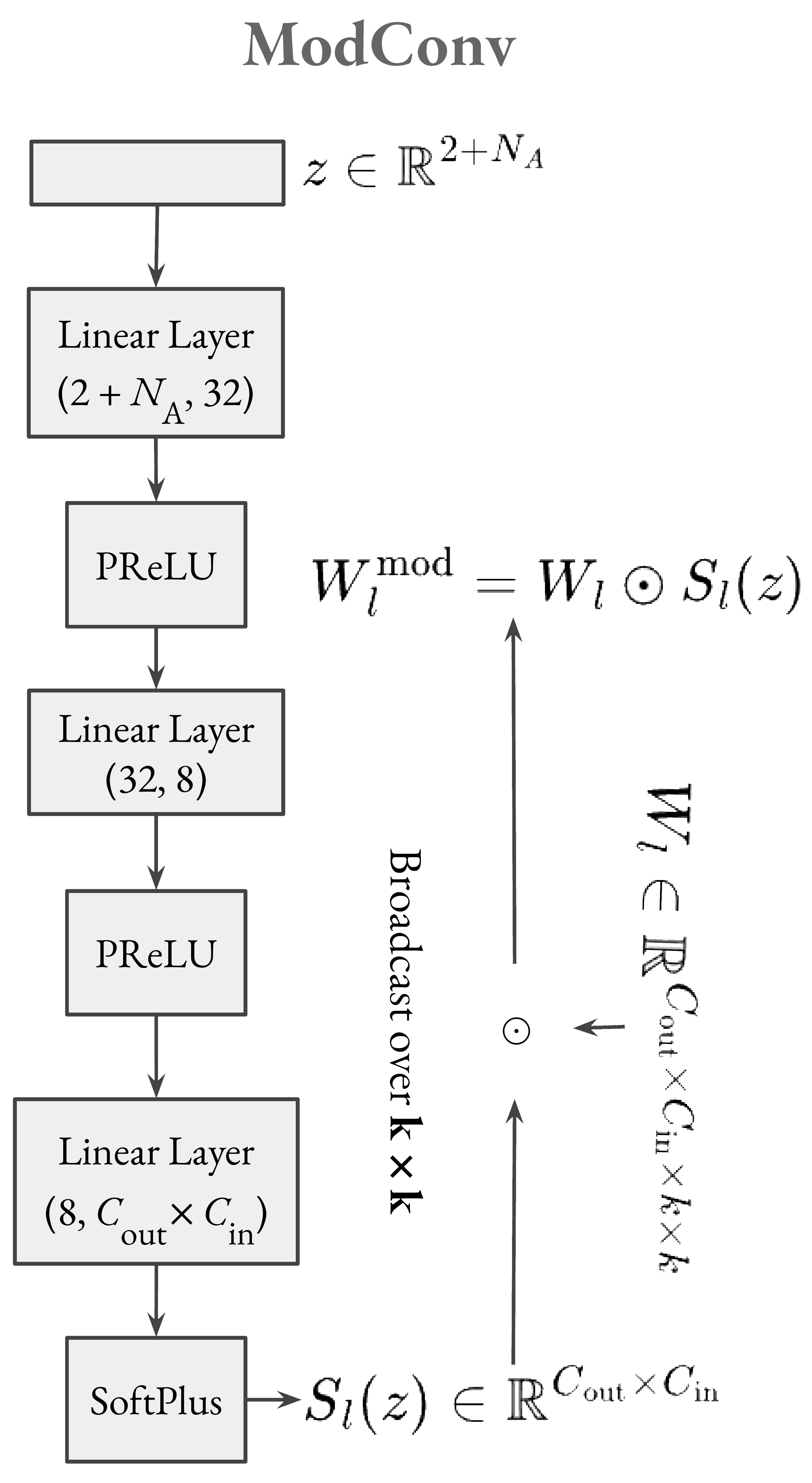}
    \caption{Architecture of the ModConv operators used in E2E VarNet reconstruction U\hyp Nets. The conditioning vector $\mathbf{z} = \left[ \log\left(\frac{N}{n_{\mathrm{R}}}\right), \log\left(100\frac{n_{\mathrm{ACS}}}{N}\right), \operatorname{onehot}(a)\right]$, containing effective acceleration, ACS fraction, and acquisition type, is passed through three fully connected layers with PReLU activations, followed by a Softplus output that produces positive scaling coefficients $S_l(z)$ for each input\hyp output channel pair. These coefficients multiply the convolutional weights of the reconstruction U\hyp Nets and are shared across their spatial kernel dimensions. Each convolution operator in the U\hyp Nets learns its own modulation network.}
    \label{fig:supp_modconv}
\end{figure}

\begin{figure}[t]
    \centering
    \includegraphics[width=0.95\columnwidth]{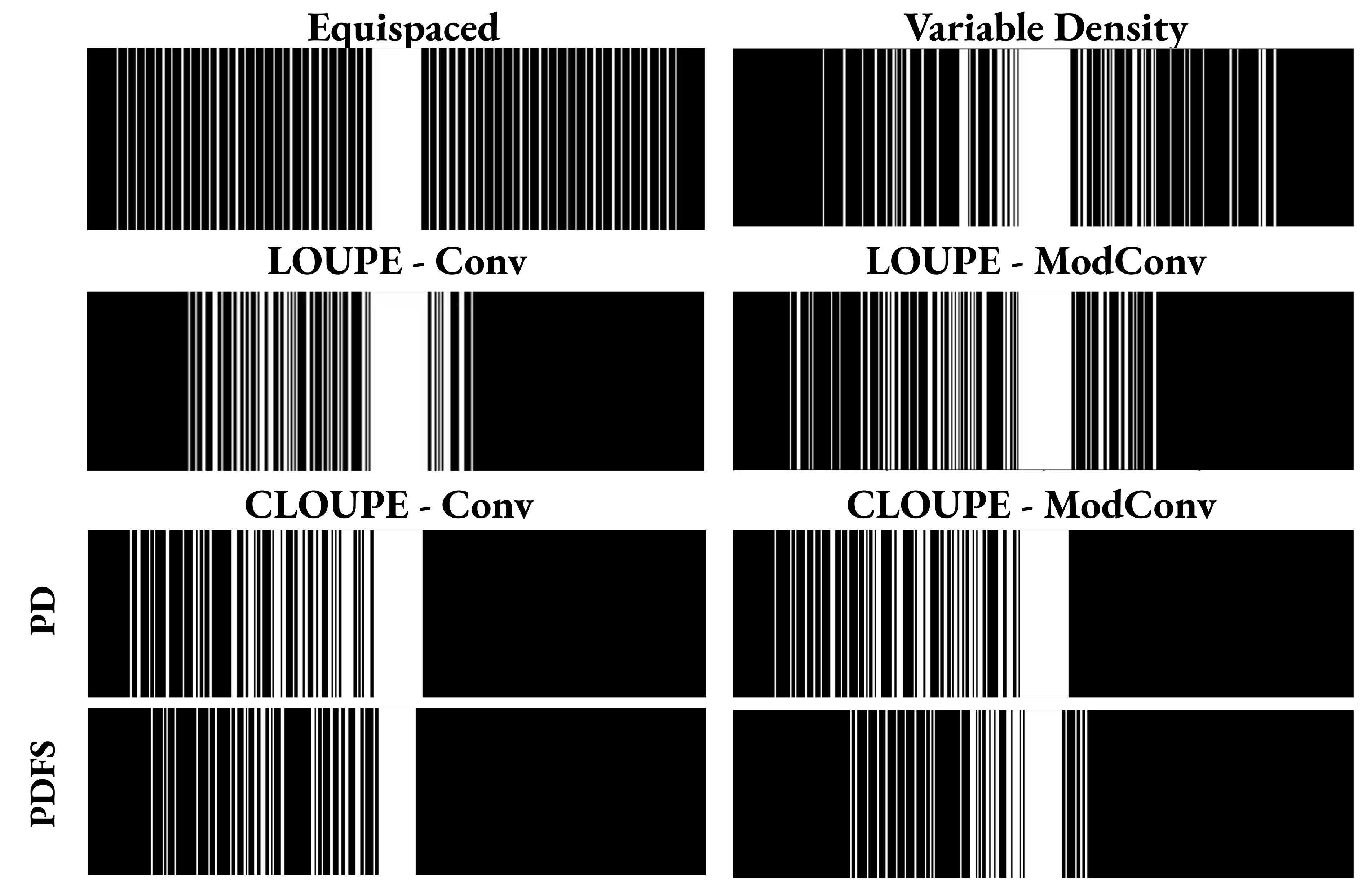}
    \caption{Comparison of equispaced, Gaussian variable density, LOUPE, and CLOUPE sampling patterns for knee PD and PDFS acquisitions at $4\times$ in\hyp plane acceleration, shown as an example of the evaluated acceleration configurations. LOUPE sampling is shared across acquisition types, whereas CLOUPE generates acquisition\hyp conditioned patterns. All methods retain a fully sampled central ACS region. Since the same in\hyp plane sampling pattern is used for both SMS factors, only the SMS1 configuration is shown.}
    \label{fig:supp_masks}
\end{figure}

\begin{table}[t]
    \centering
    \caption{Mean PSNR (dB) on the fastMRI knee and brain test sets for different in\hyp plane and SMS acceleration factors. Each sampling strategy is evaluated with standard convolutions (Conv) and ModConv\hyp based E2E VarNet. Bold indicates the highest PSNR for each configuration.}
    \label{tab:supp_psnr}
    \setlength{\tabcolsep}{5pt}
    \begin{tabular}{@{}llcccc@{}}
        \toprule
        Sampling & Recon. & $4\times1$ & $4\times2$ & $6\times1$ & $6\times2$ \\
        \midrule
        \multicolumn{6}{@{}l}{\textit{Knee}} \\
        Equispaced  & ModConv & 39.66 & 38.36 & 38.05 & 37.07 \\
                    & Conv    & 39.54 & 38.09 & 38.02 & 36.89 \\
        VD          & ModConv & 39.48 & \textbf{38.56} & 38.24 & 37.46 \\
                    & Conv    & 39.42 & 38.49 & 38.19 & 37.40 \\
        LOUPE       & ModConv & 39.52 & 38.46 & 38.36 & 37.50 \\
                    & Conv    & 39.56 & 38.31 & 38.40 & 37.40 \\
        CLOUPE      & ModConv & \textbf{39.74} & 38.50 & \textbf{38.50} & \textbf{37.51} \\
                    & Conv    & 39.34 & 38.32 & 38.21 & 37.35 \\
        \midrule
        \multicolumn{6}{@{}l}{\textit{Brain}} \\
        Equispaced  & ModConv & \textbf{40.85} & 39.31 & 39.00 & 37.70 \\
                    & Conv    & 40.51 & 38.83 & 38.61 & 37.22 \\
        VD          & ModConv & 40.45 & 39.35 & 38.99 & 37.98 \\
                    & Conv    & 40.23 & 38.98 & 38.75 & 37.64 \\
        LOUPE       & ModConv & 40.34 & 39.34 & 39.09 & 38.19 \\
                    & Conv    & 40.05 & 38.94 & 38.75 & 37.79 \\
        CLOUPE      & ModConv & 40.51 & \textbf{39.57} & \textbf{39.15} & \textbf{38.32} \\
                    & Conv    & 40.03 & 38.88 & 38.77 & 37.78 \\
        \bottomrule
    \end{tabular}
\end{table}

\clearpage

\begin{figure*}[t]
    \centering
    \includegraphics[width=0.9\textwidth]{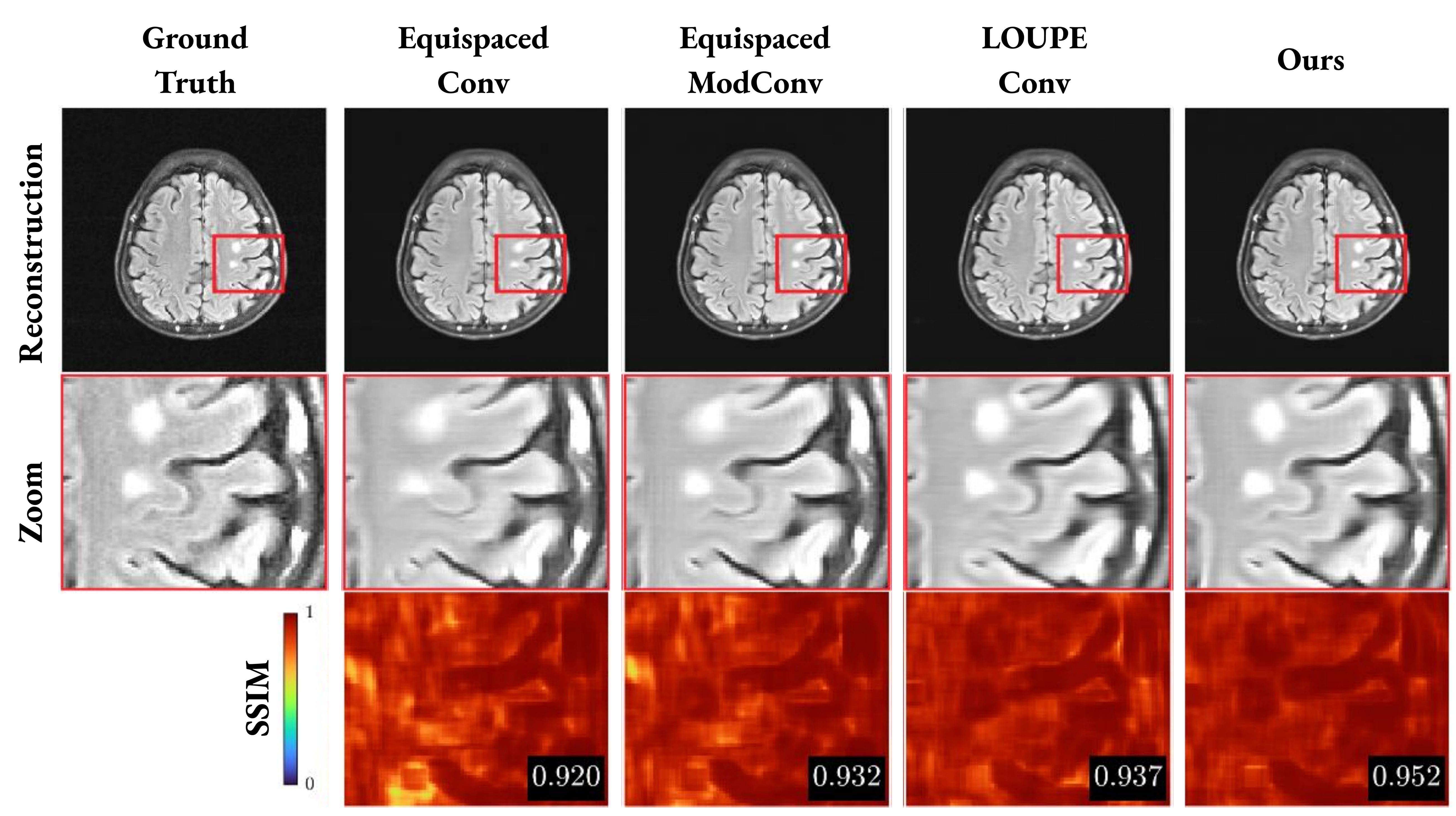}
    \caption{Additional qualitative comparison of brain FLAIR reconstructions at $6\times 2$. The magnified region highlights small hyperintense foci and adjacent cortical structures. Compared with conventional E2E VarNet, the proposed CLOUPE with ModConv (Ours) better delineates the hyperintense foci and preserves the contrast and sharpness of nearby cortical boundaries, increasing regional SSIM from 0.920 to 0.952.}
    \label{fig:supp_brain}
\end{figure*}

\begin{figure*}[t]
    \centering
    \includegraphics[width=0.9\textwidth]{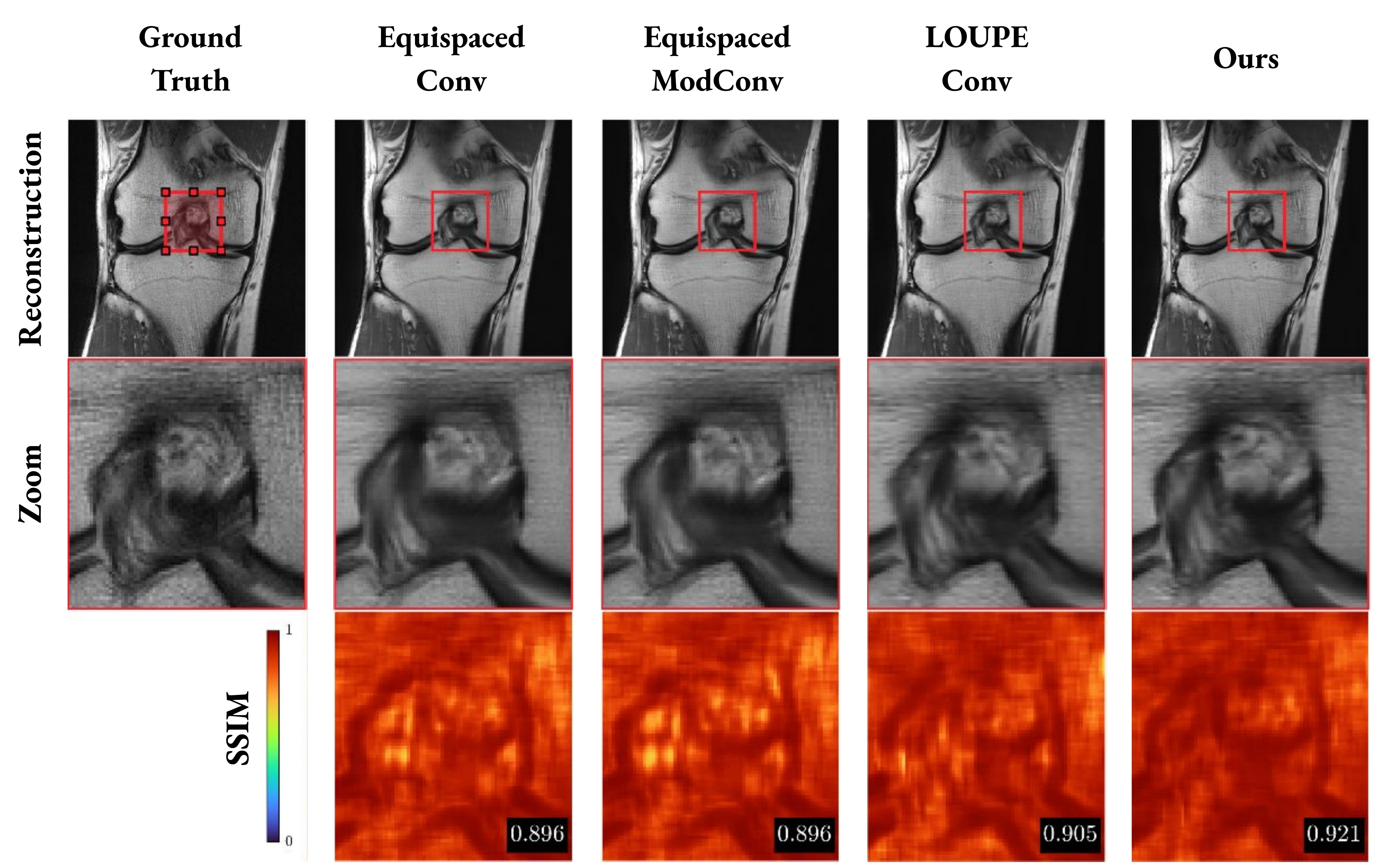}
    \caption{Qualitative comparison of knee reconstructions at $6\times2$. The magnified region highlights anatomical structures in the intercondylar region. Conventional E2E VarNet introduces blurring and loss of internal contrast, whereas our approach better preserves structural boundaries and heterogeneous signal details, increasing regional SSIM from 0.896 to 0.921.}
    \label{fig:supp_knee}
\end{figure*}

\clearpage

\setcounter{figure}{\savedfigurecounter}
\setcounter{table}{\savedtablecounter}
\setcounter{section}{\savedsectioncounter}

\endgroup


{\small
\begin{thebibliography}{59}
\providecommand{\natexlab}[1]{#1}
\providecommand{\url}[1]{\texttt{#1}}
\expandafter\ifx\csname urlstyle\endcsname\relax
  \providecommand{\doi}[1]{doi: #1}\else
  \providecommand{\doi}{doi: \begingroup \urlstyle{rm}\Url}\fi

\bibitem[Aggarwal and Jacob(2020)]{aggarwal2020jmodl}
Hemant~Kumar Aggarwal and Mathews Jacob.
\newblock {J-MoDL: Joint Model-Based Deep Learning for Optimized Sampling and
  Reconstruction}.
\newblock \emph{IEEE Journal of Selected Topics in Signal Processing},
  14\penalty0 (6):\penalty0 1151--1162, 2020.

\bibitem[Aggarwal et~al.(2019)Aggarwal, Mani, and Jacob]{aggarwal2019modl}
Hemant~K. Aggarwal, Merry~P. Mani, and Mathews Jacob.
\newblock {MoDL}: Model-based deep learning architecture for inverse problems.
\newblock \emph{IEEE Transactions on Medical Imaging}, 38\penalty0
  (2):\penalty0 394--405, 2019.

\bibitem[Alkan et~al.(2025)Alkan, Mardani, Liao, Li, Vasanawala, and
  Pauly]{alkan2025autosamp}
Cagan Alkan, Morteza Mardani, Congyu Liao, Zhitao Li, Shreyas~S. Vasanawala,
  and John~M. Pauly.
\newblock {AutoSamp}: Autoencoding k-space sampling via variational information
  maximization for {3D MRI}.
\newblock \emph{IEEE Transactions on Medical Imaging}, 44\penalty0
  (1):\penalty0 270--283, 2025.

\bibitem[Arvinte et~al.(2021)Arvinte, Vishwanath, Tewfik, and
  Tamir]{arvinte2021deep}
Marius Arvinte, Sriram Vishwanath, Ahmed~H Tewfik, and Jonathan~I Tamir.
\newblock {Deep J-Sense: Accelerated MRI reconstruction via unrolled
  alternating optimization}.
\newblock In \emph{International conference on medical image computing and
  computer-assisted intervention}, pages 350--360. Springer, 2021.

\bibitem[Bahadir et~al.(2020)Bahadir, Wang, Dalca, and
  Sabuncu]{bahadir2020loupe}
{\c{C}}a{\u{g}}la~D. Bahadir, Alan~Q. Wang, Adrian~V. Dalca, and Mert~R.
  Sabuncu.
\newblock {Deep-Learning-Based Optimization of the Under-Sampling Pattern in
  MRI}.
\newblock \emph{IEEE Transactions on Computational Imaging}, 6:\penalty0
  1139--1152, 2020.

\bibitem[Bakker et~al.(2022)Bakker, Muckley, Romero-Soriano, Drozdzal, and
  Pineda]{bakker2022policies}
Tim Bakker, Matthew Muckley, Adriana Romero-Soriano, Michal Drozdzal, and Luis
  Pineda.
\newblock {On learning adaptive acquisition policies for undersampled
  multi-coil MRI reconstruction}.
\newblock In \emph{Proceedings of the 5th International Conference on Medical
  Imaging with Deep Learning}, pages 63--85. PMLR, 2022.

\bibitem[Breuer et~al.(2005)Breuer, Blaimer, Heidemann, Mueller, Griswold, and
  Jakob]{breuer2005caipirinha}
Felix~A. Breuer, Martin Blaimer, Robin~M. Heidemann, Matthias~F. Mueller,
  Mark~A. Griswold, and Peter~M. Jakob.
\newblock {Controlled aliasing in parallel imaging results in higher
  acceleration (CAIPIRINHA) for multi-slice imaging}.
\newblock \emph{Magnetic Resonance in Medicine}, 53\penalty0 (3):\penalty0
  684--691, 2005.

\bibitem[Cauley et~al.(2014)Cauley, Polimeni, Bhat, Wald, and
  Setsompop]{cauley2014interslice}
Stephen~F. Cauley, Jonathan~R. Polimeni, Himanshu Bhat, Lawrence~L. Wald, and
  Kawin Setsompop.
\newblock {Interslice leakage artifact reduction technique for simultaneous
  multislice acquisitions}.
\newblock \emph{Magnetic Resonance in Medicine}, 72:\penalty0 93--102, 2014.

\bibitem[Chen et~al.(2026)Chen, Johnson, and Lui]{chen2026challenge}
Shengjia Chen, Patricia~M Johnson, and Yvonne~W Lui.
\newblock {The Challenge of Rendering Abnormalities Accurately Using Deep
  Learning-Based Reconstruction in Accelerated Brain MRI: A Disproportionate
  Loss of Clinically Relevant Image Information at Higher Rates of
  Acceleration}.
\newblock \emph{Investigative Radiology}, 2026.

\bibitem[Demirel et~al.(2023)Demirel, Yaman, Shenoy, Moeller, Weing{\"a}rtner,
  and Ak{\c{c}}akaya]{demirel2023signal}
Omer~Burak Demirel, Burhaneddin Yaman, Chetan Shenoy, Steen Moeller, Sebastian
  Weing{\"a}rtner, and Mehmet Ak{\c{c}}akaya.
\newblock {Signal intensity informed multi-coil encoding operator for
  physics-guided deep learning reconstruction of highly accelerated myocardial
  perfusion CMR}.
\newblock \emph{Magnetic Resonance in Medicine}, 89\penalty0 (1):\penalty0
  308--321, 2023.

\bibitem[Eo et~al.(2018)Eo, Jun, Kim, Jang, Lee, and Hwang]{eo2018kiki}
Taejoon Eo, Yohan Jun, Taeseong Kim, Jinseong Jang, Ho-Joon Lee, and Dosik
  Hwang.
\newblock {KIKI-net: cross-domain convolutional neural networks for
  reconstructing undersampled magnetic resonance images}.
\newblock \emph{Magnetic resonance in medicine}, 80\penalty0 (5):\penalty0
  2188--2201, 2018.

\bibitem[Gautam et~al.(2026)Gautam, Li, Seiberlich, Fessler, and
  Ravishankar]{gautam2026suno}
Siddhant Gautam, Angqi Li, Nicole Seiberlich, Jeffrey~A. Fessler, and Saiprasad
  Ravishankar.
\newblock {Scan-Adaptive MRI Undersampling Using Neighbor-Based Optimization
  (SUNO)}.
\newblock \emph{IEEE Transactions on Computational Imaging}, 12:\penalty0
  601--613, 2026.

\bibitem[Giannakopoulos et~al.(2024)Giannakopoulos, Muckley, Kim, Breen,
  Johnson, Lui, and Lattanzi]{giannakopoulos2024accelerated}
Ilias~I Giannakopoulos, Matthew~J Muckley, Jesi Kim, Matthew Breen, Patricia~M
  Johnson, Yvonne~W Lui, and Riccardo Lattanzi.
\newblock {Accelerated MRI reconstructions via variational network and feature
  domain learning}.
\newblock \emph{Scientific Reports}, 14\penalty0 (1):\penalty0 10991, 2024.

\bibitem[Giannakopoulos et~al.(2026)Giannakopoulos, Muthukumar, Lui, and
  Lattanzi]{giannakopoulos2026pixelwise}
Ilias~I Giannakopoulos, Lokesh B~Gautham Muthukumar, Yvonne~W Lui, and Riccardo
  Lattanzi.
\newblock {Pixelwise Uncertainty Quantification of Accelerated MRI
  Reconstruction}.
\newblock \emph{Magnetic Resonance in Medicine}, 96\penalty0 (6):\penalty0
  2937--2949, 2026.

\bibitem[G{\"o}zc{\"u} et~al.(2018)G{\"o}zc{\"u}, Mahabadi, Li, Ilicak,
  {\c{C}}ukur, Scarlett, and Cevher]{gozcu2018learning}
Baran G{\"o}zc{\"u}, Rabeeh~Karimi Mahabadi, Yen-Huan Li, Efe Ilicak, Tolga
  {\c{C}}ukur, Jonathan Scarlett, and Volkan Cevher.
\newblock {Learning-Based Compressive MRI}.
\newblock \emph{IEEE Transactions on Medical Imaging}, 37\penalty0
  (6):\penalty0 1394--1406, 2018.

\bibitem[Griswold et~al.(2002)Griswold, Jakob, Heidemann, Nittka, Jellus, Wang,
  Kiefer, and Haase]{griswold2002grappa}
Mark~A. Griswold, Peter~M. Jakob, Robin~M. Heidemann, Mathias Nittka, Vladimir
  Jellus, Jianmin Wang, Berthold Kiefer, and Axel Haase.
\newblock Generalized autocalibrating partially parallel acquisitions
  ({GRAPPA}).
\newblock \emph{Magnetic Resonance in Medicine}, 47\penalty0 (6):\penalty0
  1202--1210, 2002.

\bibitem[Hammernik et~al.(2018)Hammernik, Klatzer, Kobler, Recht, Sodickson,
  Pock, and Knoll]{hammernik2018varnet}
Kerstin Hammernik, Teresa Klatzer, Erich Kobler, Michael~P. Recht, Daniel~K.
  Sodickson, Thomas Pock, and Florian Knoll.
\newblock Learning a variational network for reconstruction of accelerated
  {MRI} data.
\newblock \emph{Magnetic Resonance in Medicine}, 79\penalty0 (6):\penalty0
  3055--3071, 2018.

\bibitem[He et~al.(2015)He, Zhang, Ren, and Sun]{he2015delving}
Kaiming He, Xiangyu Zhang, Shaoqing Ren, and Jian Sun.
\newblock {Delving deep into rectifiers: Surpassing human-level performance on
  imagenet classification}.
\newblock In \emph{Proceedings of the IEEE international conference on computer
  vision}, pages 1026--1034, 2015.

\bibitem[Holm(1979)]{holm1979simple}
Sture Holm.
\newblock {A Simple Sequentially Rejective Multiple Test Procedure}.
\newblock \emph{Scandinavian Journal of Statistics}, 6\penalty0 (2):\penalty0
  65--70, 1979.

\bibitem[Huang et~al.(2026)Huang, Luo, Zhao, Liu, Wang, Yang, Liu, Guo, Wang,
  Zhang, and Lyu]{huang2026sms}
Shoujin Huang, Guanxiong Luo, Yunlin Zhao, Yilong Liu, Yuwan Wang, Kexin Yang,
  Jingzhe Liu, Hua Guo, Min Wang, Lingyan Zhang, and Mengye Lyu.
\newblock {Robust simultaneous multislice MRI reconstruction using slice-wise
  learned generative diffusion priors}.
\newblock \emph{Medical Image Analysis}, 108:\penalty0 103851, 2026.

\bibitem[Huang and Belongie(2017)]{huang2017arbitrary}
Xun Huang and Serge Belongie.
\newblock {Arbitrary style transfer in real-time with adaptive instance
  normalization}.
\newblock In \emph{2017 IEEE international conference on computer vision
  (ICCV)}, pages 1510--1519. IEEE, 2017.

\bibitem[Huijben et~al.(2020)Huijben, Veeling, and van Sloun]{huijben2020dps}
Iris A.~M. Huijben, Bastiaan~S. Veeling, and Ruud J.~G. van Sloun.
\newblock {Deep Probabilistic Subsampling for Task-Adaptive Compressed
  Sensing}.
\newblock In \emph{International Conference on Learning Representations
  (ICLR)}, 2020.

\bibitem[Johnson et~al.(2023)Johnson, Lin, Zbontar, Zitnick, Sriram, Muckley,
  Babb, Kline, Ciavarra, Alaia, et~al.]{johnson2023deep}
Patricia~M Johnson, Dana~J Lin, Jure Zbontar, C~Lawrence Zitnick, Anuroop
  Sriram, Matthew Muckley, James~S Babb, Mitchell Kline, Gina Ciavarra, Erin
  Alaia, et~al.
\newblock {Deep learning reconstruction enables prospectively accelerated
  clinical knee MRI}.
\newblock \emph{Radiology}, 307\penalty0 (2):\penalty0 e220425, 2023.

\bibitem[Kastryulin et~al.(2023)Kastryulin, Zakirov, Pezzotti, and
  Dylov]{kastryulin2023image}
Sergey Kastryulin, Jamil Zakirov, Nicola Pezzotti, and Dmitry~V Dylov.
\newblock {Image quality assessment for magnetic resonance imaging}.
\newblock \emph{IEEE Access}, 11:\penalty0 14154--14168, 2023.

\bibitem[Knoll et~al.(2020)Knoll, Zbontar, Sriram, Muckley, Bruno, Defazio,
  Parente, Geras, Katsnelson, Chandarana, Zhang, Drozdzal, Romero, Rabbat,
  Vincent, Pinkerton, Wang, Yakubova, Owens, Zitnick, Recht, Sodickson, and
  Lui]{knoll2020fastmri}
Florian Knoll, Jure Zbontar, Anuroop Sriram, Matthew~J. Muckley, Mary Bruno,
  Aaron Defazio, Marc Parente, Krzysztof~J. Geras, Joe Katsnelson, Hersh
  Chandarana, Zizhao Zhang, Michal Drozdzal, Adriana Romero, Michael Rabbat,
  Pascal Vincent, James Pinkerton, Duo Wang, Nafissa Yakubova, Erich Owens,
  C.~Lawrence Zitnick, Michael~P. Recht, Daniel~K. Sodickson, and Yvonne~W.
  Lui.
\newblock {fastMRI}: A publicly available raw {k}-space and {DICOM} dataset of
  knee images for accelerated {MR} image reconstruction using machine learning.
\newblock \emph{Radiology: Artificial Intelligence}, 2\penalty0 (1):\penalty0
  e190007, 2020.

\bibitem[Lai et~al.(2026)Lai, Zhang, Ma, Qiu, Li, and
  Wang]{lai2026multicontrast}
Zongying Lai, Haotian Zhang, Qiaoyu Ma, Yiran Qiu, Hong Li, and Jiechao Wang.
\newblock {Multi-contrast magnetic resonance image reconstruction joint with
  one-dimensional or two-dimensional sampling patterns optimization}.
\newblock \emph{Neurocomputing}, 665:\penalty0 132181, 2026.

\bibitem[Lei et~al.(2024)Lei, Hu, Fang, and Zhang]{lei2024dual}
Pengcheng Lei, Le Hu, Faming Fang, and Guixu Zhang.
\newblock {Joint Under-Sampling Pattern and Dual-Domain Reconstruction for
  Accelerating Multi-Contrast MRI}.
\newblock \emph{IEEE Transactions on Image Processing}, 33:\penalty0
  4686--4701, 2024.

\bibitem[Lin et~al.(2021)Lin, Johnson, Knoll, and Lui]{lin2021artificial}
Dana~J Lin, Patricia~M Johnson, Florian Knoll, and Yvonne~W Lui.
\newblock {Artificial intelligence for MR image reconstruction: an overview for
  clinicians}.
\newblock \emph{Journal of Magnetic Resonance Imaging}, 53\penalty0
  (4):\penalty0 1015--1028, 2021.

\bibitem[Lin and Heckel(2023)]{lin2023robustness}
Kang Lin and Reinhard Heckel.
\newblock {Robustness of deep learning for accelerated MRI: benefits of diverse
  training data}.
\newblock \emph{arXiv preprint arXiv:2312.10271}, 2023.

\bibitem[Lustig et~al.(2007)Lustig, Donoho, and Pauly]{lustig2007sparse}
Michael Lustig, David Donoho, and John~M. Pauly.
\newblock Sparse {MRI}: The application of compressed sensing for rapid {MR}
  imaging.
\newblock \emph{Magnetic Resonance in Medicine}, 58\penalty0 (6):\penalty0
  1182--1195, 2007.

\bibitem[Moriakov et~al.(2026)Moriakov, Yiasemis, Sonke, and
  Teuwen]{moriakov2026conditional}
Nikita Moriakov, George Yiasemis, Jan-Jakob Sonke, and Jonas Teuwen.
\newblock {Conditional Learned Reconstruction for Medical Imaging}.
\newblock In \emph{Proceedings of the 9th International Conference on Medical
  Imaging with Deep Learning}, pages 754--780. PMLR, 2026.

\bibitem[Mostapha et~al.(2025)Mostapha, Koerzdoerfer, Raithel, Janardhanan,
  Nadar, Leonhardt, Vosshenrich, Bruno, and Fritz]{mostapha2025sms}
Mahmoud Mostapha, Gregor Koerzdoerfer, Esther Raithel, Nirmal Janardhanan,
  Mariappan~S. Nadar, Yannik Leonhardt, Jan Vosshenrich, Mary Bruno, and Jan
  Fritz.
\newblock {An end-to-end deep learning method for reconstructing SMS-PI
  accelerated musculoskeletal MRI}.
\newblock \emph{Medical Physics}, 52\penalty0 (12):\penalty0 e70178, 2025.

\bibitem[Muckley et~al.(2021)Muckley, Riemenschneider, Radmanesh, Kim, Jeong,
  Ko, Jun, Shin, Hwang, Mostapha, Arberet, Nickel, Ramzi, Ciuciu, Starck,
  Teuwen, Karkalousos, Zhang, Sriram, Huang, Yakubova, Lui, and
  Knoll]{muckley2021fastmri}
Matthew~J. Muckley, Bruno Riemenschneider, Alireza Radmanesh, Sunwoo Kim, Geunu
  Jeong, Jingyu Ko, Yohan Jun, Hyungseob Shin, Dosik Hwang, Mahmoud Mostapha,
  Simon Arberet, Dominik Nickel, Zaccharie Ramzi, Philippe Ciuciu, Jean-Luc
  Starck, Jonas Teuwen, Dimitrios Karkalousos, Chaoping Zhang, Anuroop Sriram,
  Zhengnan Huang, Nafissa Yakubova, Yvonne~W. Lui, and Florian Knoll.
\newblock Results of the 2020 {fastMRI} challenge for machine learning {MR}
  image reconstruction.
\newblock \emph{IEEE Transactions on Medical Imaging}, 40\penalty0
  (9):\penalty0 2306--2317, 2021.

\bibitem[Peng et~al.(2022)Peng, Feng, Zhao, and Liu]{peng2022cvpr}
Wei Peng, Li Feng, Guoying Zhao, and Fang Liu.
\newblock {Learning Optimal K-Space Acquisition and Reconstruction Using
  Physics-Informed Neural Networks}.
\newblock In \emph{Proceedings of the IEEE/CVF Conference on Computer Vision
  and Pattern Recognition (CVPR)}, pages 20794--20803, 2022.

\bibitem[Perez et~al.(2018)Perez, Strub, De~Vries, Dumoulin, and
  Courville]{perez2018film}
Ethan Perez, Florian Strub, Harm De~Vries, Vincent Dumoulin, and Aaron
  Courville.
\newblock Film: Visual reasoning with a general conditioning layer.
\newblock \emph{Proceedings of the AAAI Conference on Artificial Intelligence},
  32\penalty0 (1), 2018.

\bibitem[Pineda et~al.(2020)Pineda, Basu, Romero, Calandra, and
  Drozdzal]{pineda2020active}
Luis Pineda, Sumana Basu, Adriana Romero, Roberto Calandra, and Michal
  Drozdzal.
\newblock Active {MR} k-space sampling with reinforcement learning.
\newblock In \emph{Medical Image Computing and Computer Assisted Intervention
  -- MICCAI 2020}, pages 23--33. Springer, 2020.

\bibitem[Pruessmann et~al.(1999)Pruessmann, Weiger, Scheidegger, and
  Boesiger]{pruessmann1999sense}
Klaas~P. Pruessmann, Markus Weiger, Markus~B. Scheidegger, and Peter Boesiger.
\newblock {SENSE}: Sensitivity encoding for fast {MRI}.
\newblock \emph{Magnetic Resonance in Medicine}, 42\penalty0 (5):\penalty0
  952--962, 1999.

\bibitem[Radmanesh et~al.(2022)Radmanesh, Muckley, Murrell, Lindsey, Sriram,
  Knoll, Sodickson, and Lui]{radmanesh2022limits}
Alireza Radmanesh, Matthew~J. Muckley, Tullie Murrell, Emma Lindsey, Anuroop
  Sriram, Florian Knoll, Daniel~K. Sodickson, and Yvonne~W. Lui.
\newblock Exploring the acceleration limits of deep learning variational
  network-based two-dimensional brain {MRI}.
\newblock \emph{Radiology: Artificial Intelligence}, 4\penalty0 (6):\penalty0
  e210313, 2022.

\bibitem[Razumov et~al.(2023)Razumov, Rogov, and Dylov]{razumov2023optimal}
Artem Razumov, Oleg Rogov, and Dmitry~V. Dylov.
\newblock Optimal mri undersampling patterns for ultimate benefit of medical
  vision tasks.
\newblock \emph{Magnetic Resonance Imaging}, 103:\penalty0 37--47, 2023.

\bibitem[Seo et~al.(2022)Seo, Luu, Choi, and Park]{seo2022multicontrast}
Sunghun Seo, Huan~Minh Luu, Seung~Hong Choi, and Sung-Hong Park.
\newblock {Simultaneously optimizing sampling pattern for joint acceleration of
  multi-contrast MRI using model-based deep learning}.
\newblock \emph{Medical Physics}, 49\penalty0 (9):\penalty0 5964--5980, 2022.

\bibitem[Setsompop et~al.(2012)Setsompop, Gagoski, Polimeni, Witzel, Wedeen,
  and Wald]{setsompop2012blipped}
Kawin Setsompop, Borjan~A. Gagoski, Jonathan~R. Polimeni, Thomas Witzel, Van~J.
  Wedeen, and Lawrence~L. Wald.
\newblock {Blipped-controlled aliasing in parallel imaging for simultaneous
  multislice echo planar imaging with reduced g-factor penalty}.
\newblock \emph{Magnetic Resonance in Medicine}, 67\penalty0 (5):\penalty0
  1210--1224, 2012.

\bibitem[Singh et~al.(2023)Singh, Monga, de~Moura, Zhang, Zibetti, and
  Regatte]{singh2023emerging}
Dilbag Singh, Anmol Monga, Hector~L de Moura, Xiaoxia Zhang, Marcelo~VW
  Zibetti, and Ravinder~R Regatte.
\newblock {Emerging trends in fast MRI using deep-learning reconstruction on
  undersampled k-space data: a systematic review}.
\newblock \emph{Bioengineering}, 10\penalty0 (9):\penalty0 1012, 2023.

\bibitem[Sodickson and Manning(1997)]{sodickson1997smash}
Daniel~K. Sodickson and Warren~J. Manning.
\newblock Simultaneous acquisition of spatial harmonics ({SMASH}): Fast imaging
  with radiofrequency coil arrays.
\newblock \emph{Magnetic Resonance in Medicine}, 38\penalty0 (4):\penalty0
  591--603, 1997.

\bibitem[Sriram et~al.(2020)Sriram, Zbontar, Murrell, Defazio, Zitnick,
  Yakubova, Knoll, and Johnson]{sriram2020varnet}
Anuroop Sriram, Jure Zbontar, Tullie Murrell, Aaron Defazio, C.~Lawrence
  Zitnick, Nafissa Yakubova, Florian Knoll, and Patricia Johnson.
\newblock End-to-end variational networks for accelerated {MRI} reconstruction.
\newblock In \emph{Medical Image Computing and Computer Assisted Intervention
  -- MICCAI 2020}, pages 64--73. Springer, 2020.

\bibitem[Van~Gorp et~al.(2021)Van~Gorp, Huijben, Veeling, Pezzotti, and
  Van~Sloun]{vangorp2021active}
Hans Van~Gorp, Iris Huijben, Bastiaan~S. Veeling, Nicola Pezzotti, and Ruud
  J.~G. Van~Sloun.
\newblock {Active Deep Probabilistic Subsampling}.
\newblock In \emph{Proceedings of the 38th International Conference on Machine
  Learning}, pages 10509--10518. PMLR, 2021.

\bibitem[Wang et~al.(2022{\natexlab{a}})Wang, Luo, Nielsen, Noll, and
  Fessler]{wang2022bjork}
Guanhua Wang, Tianrui Luo, Jon-Fredrik Nielsen, Douglas~C. Noll, and Jeffrey~A.
  Fessler.
\newblock B-spline parameterized joint optimization of reconstruction and
  {K}-space trajectories ({BJORK}) for accelerated {2D MRI}.
\newblock \emph{IEEE Transactions on Medical Imaging}, 41\penalty0
  (9):\penalty0 2318--2330, 2022{\natexlab{a}}.

\bibitem[Wang et~al.(2022{\natexlab{b}})Wang, Yang, Yang, Xu, Cai, and
  Cai]{wang2022cartesian}
Jiechao Wang, Qinqin Yang, Qizhi Yang, Lina Xu, Congbo Cai, and Shuhui Cai.
\newblock {Joint optimization of Cartesian sampling patterns and reconstruction
  for single-contrast and multi-contrast fast magnetic resonance imaging}.
\newblock \emph{Computer Methods and Programs in Biomedicine}, 226:\penalty0
  107150, 2022{\natexlab{b}}.

\bibitem[Wang et~al.(2004)Wang, Bovik, Sheikh, and Simoncelli]{wang2004ssim}
Zhou Wang, Alan~C. Bovik, Hamid~R. Sheikh, and Eero~P. Simoncelli.
\newblock Image quality assessment: From error visibility to structural
  similarity.
\newblock \emph{IEEE Transactions on Image Processing}, 13\penalty0
  (4):\penalty0 600--612, 2004.

\bibitem[Weber et~al.(2024)Weber, Ingrisch, Bischl, and
  R{\"u}gamer]{weber2024prom}
Tobias Weber, Michael Ingrisch, Bernd Bischl, and David R{\"u}gamer.
\newblock Constrained probabilistic mask learning for task-specific
  undersampled {MRI} reconstruction.
\newblock In \emph{Proceedings of the IEEE/CVF Winter Conference on
  Applications of Computer Vision (WACV)}, 2024.

\bibitem[Weiss et~al.(2021)Weiss, Senouf, Vedula, Michailovich, Zibulevsky, and
  Bronstein]{weiss2021pilot}
Tomer Weiss, Ortal Senouf, Sanketh Vedula, Oleg Michailovich, Michael
  Zibulevsky, and Alex Bronstein.
\newblock {PILOT}: Physics-informed learned optimized trajectories for
  accelerated {MRI}.
\newblock \emph{Machine Learning for Biomedical Imaging}, 2021:\penalty0 1--23,
  2021.

\bibitem[Xie et~al.(2022)Xie, Zhang, Zhang, and Ji]{xie2022puert}
Jingfen Xie, Jian Zhang, Yongbing Zhang, and Xiangyang Ji.
\newblock {PUERT}: Probabilistic under-sampling and explicable reconstruction
  network for {CS-MRI}.
\newblock \emph{IEEE Journal of Selected Topics in Signal Processing},
  16\penalty0 (4):\penalty0 737--749, 2022.

\bibitem[{Xu, Ruru and Oksuz, Ilkay}(2026)]{xu2026brain}
{Xu, Ruru and Oksuz, Ilkay}.
\newblock Optimized k-space under-sampling for brain mri reconstruction with
  reinforcement learning.
\newblock \emph{Pattern Recognition Letters}, 203:\penalty0 92--98, 2026.

\bibitem[Xue et~al.(2022)Xue, Cheng, Han, Sun, Fang, Liu, Cheng, Jin, and
  Bai]{xue2022probabilistic}
Shengke Xue, Zhaowei Cheng, Guangxu Han, Chaoliang Sun, Ke Fang, Yingchao Liu,
  Jian Cheng, Xinyu Jin, and Ruiliang Bai.
\newblock {2D} probabilistic undersampling pattern optimization for {MR} image
  reconstruction.
\newblock \emph{Medical Image Analysis}, 77:\penalty0 102346, 2022.

\bibitem[Yang et~al.(2023)Yang, Li, Liu, Nie, Lio, Qi, and
  Shen]{yang2023complementary}
Junwei Yang, Xiao-Xin Li, Feihong Liu, Dong Nie, Pietro Lio, Haikun Qi, and
  Dinggang Shen.
\newblock Fast multi-contrast {MRI} acquisition by optimal sampling of
  information complementary to pre-acquired {MRI} contrast.
\newblock \emph{IEEE Transactions on Medical Imaging}, 42\penalty0
  (5):\penalty0 1363--1373, 2023.

\bibitem[Zhang et~al.(2020)Zhang, Zhang, Wang, Zhang, Sabuncu, Spincemaille,
  Nguyen, and Wang]{zhang2020multicoilloupe}
Jinwei Zhang, Hang Zhang, Alan Wang, Qihao Zhang, Mert Sabuncu, Pascal
  Spincemaille, Thanh~D. Nguyen, and Yi Wang.
\newblock Extending {LOUPE} for {K}-space under-sampling pattern optimization
  in multi-coil {MRI}.
\newblock In \emph{Machine Learning for Medical Image Reconstruction (MLMIR
  2020)}, pages 91--101. Springer, 2020.

\bibitem[Zhang et~al.(2019)Zhang, Romero, Muckley, Vincent, Yang, and
  Drozdzal]{zhang2019active}
Zizhao Zhang, Adriana Romero, Matthew~J. Muckley, Pascal Vincent, Lin Yang, and
  Michal Drozdzal.
\newblock Reducing uncertainty in undersampled {MRI} reconstruction with active
  acquisition.
\newblock In \emph{Proceedings of the IEEE/CVF Conference on Computer Vision
  and Pattern Recognition (CVPR)}, 2019.

\bibitem[Zibetti and Regatte(2025)]{zibetti2025adjust}
Marcelo~VW Zibetti and Ravinder~R Regatte.
\newblock {Adjust to your imaging scenario: Learning and optimizing MRI data
  sampling}.
\newblock In \emph{Advances in Magnetic Resonance Technology and Applications},
  pages 91--128. Elsevier, 2025.

\bibitem[Zibetti et~al.(2021)Zibetti, Herman, and Regatte]{zibetti2021bass}
Marcelo V.~W. Zibetti, Gabor~T. Herman, and Ravinder~R. Regatte.
\newblock Fast data-driven learning of parallel {MRI} sampling patterns for
  large scale problems.
\newblock \emph{Scientific Reports}, 11:\penalty0 19312, 2021.

\bibitem[Zibetti et~al.(2022)Zibetti, Knoll, and
  Regatte]{zibetti2022alternating}
Marcelo V.~W. Zibetti, Florian Knoll, and Ravinder~R. Regatte.
\newblock {Alternating Learning Approach for Variational Networks and
  Undersampling Pattern in Parallel MRI Applications}.
\newblock \emph{IEEE Transactions on Computational Imaging}, 8:\penalty0
  449--461, 2022.
 
\end{thebibliography}
}
\end{document}